\documentclass[11pt]{article}
\usepackage{lmodern}
\usepackage{setspace,graphicx,enumitem,geometry}
\usepackage[english]{babel}
\usepackage[labelfont=bf]{caption}
\usepackage{authblk,natbib,amsmath,amssymb,xcolor,array}
\usepackage{multirow,threeparttable,booktabs,tabularx}
\usepackage[colorlinks=true,linkcolor=black,citecolor=black,urlcolor=blue!50!black]{hyperref}

\newcolumntype{L}{>{\raggedright\arraybackslash}X}
\providecommand{\U}[1]{\protect \rule{.1in}{.1in}}
\newtheorem{theorem}{Theorem}
\newtheorem{lemma}{Lemma}
\newtheorem{proposition}{Proposition}

\newtheorem{corollary}{Corollary}
\newtheorem{assumption}{Assumption}
\newtheorem{remark}{Remark}

\newtheorem{definition}{Definition}

\numberwithin{equation}{section}

\begin{document}

\title{\textbf{Correlated Factor Loadings in Short Panels: A Nonparametric Mundlak Approach\thanks{Soberon, A. and Rodriguez-Poo, J.M. acknowledge financial support from the I+D+i project Ref. PID2024-156871NB-I00 financed by MICIU/AEI/10.13039/501100011033 and by FEDER, UE.}}}
\author[a]{Georg Keilbar}
\author[b]{Juan M. Rodriguez-Poo}
\author[c]{Alexandra Soberon}
\author[d]{Weining Wang}

\affil[a]{\small{School of Business and Economics, Humboldt-Universit\"at zu Berlin, Berlin, Germany}}
\affil[b,c]{\small{Department of Economics, Universidad de Cantabria, Spain}}
\affil[b,c]{\small{Santander Financial Institute (SANFI)}}
\affil[d]{\small{School of Economics, University of Bristol, Bristol, UK}}

\maketitle

\begin{abstract}
\noindent Energy-intensive industries in European manufacturing are the most heavily taxed on environmental grounds and most exposed to common energy shocks. Motivated by this, we study interactive fixed effects panel models with a fixed number of periods in which the factor loadings are correlated with the regressors. Extending the Mundlak-Chamberlain correlated random effects approach from additive effects to factor loadings, we model the loadings as an unknown smooth function of the time averages of the regressors plus an idiosyncratic component. Projecting out a sieve basis in these averages removes the factors and the correlated part of the loadings and yields a closed-form least squares estimator. The number of factors need not be specified or estimated, and may exceed the number of periods. With a linear sieve, the estimator reduces to a two-way fixed effects regression augmented with interactions between the time averages and period indicators. The estimator is $\sqrt{N}$-consistent and asymptotically normal whether or not part of the loadings remains unexplained, so the same cluster-robust plug-in variance estimator and multiplier bootstrap apply. Plug-in coverage is uniform over the scale of the unexplained loadings. Under spherical errors, the estimator attains the efficiency bound of a partially linear model with unrestricted period-specific nuisance functions. Simulations confirm these properties in very short panels. Applied to 210 country-industry pairs of European Union manufacturing, the estimated association between environmental taxes and labour productivity is small and not significant, contrary to both the traditional view and the strong version of the Porter hypothesis. 
\end{abstract}


\section{Introduction}

Panel data are a natural tool for studying how economic units (households, firms, regions or countries) respond to aggregate disturbances. However, a pervasive feature of such data is that units share common shocks, such as recessions, swings in energy prices, or technological change, yet differ markedly in how strongly they are affected by them, and these differences are rarely random. The sensitivity of corporate investment to monetary policy depends on firms' financial risk \citep{ottonello2020,David_Giacomuni_Jiao_Wang2026}; the regional incidence of monetary shocks on the local weight of manufacturing \citep{carlino1998}; and the reaction of industrial employment and emissions to energy prices, on plant-level energy intensity \citep{marin2021}. In econometric terms, this cross-sectional dependence (CSD) is captured by a factor structure $\lambda_i^\top f_t$ in the error term, where $f_t$ collects the unobserved common shocks and $\lambda_i$ are the corresponding factor loadings which measure each unit's exposure to them. When these loadings are correlated with the regressors, estimators that ignore the factor component suffer from an omitted-variable bias and are generally inconsistent \citep[among others]{pesaran2006,bai2009}.

The difficulty is compounded when the time dimension is short, as is frequently the case when data collection began recently, when annual observations are averaged over several years to attenuate measurement error, or when surveys are conducted at low frequency. In these circumstances, the traditional remedies lose much of their appeal. On the one hand, within and first-difference transformations remove $\lambda_i^\top f_t$ only when it reduces to a purely additive two-way structure. On the other hand, the approaches that explicitly account for the unobserved factors were designed for panels with a large number of periods, whether they estimate slopes, factors and loadings jointly by iterated least squares, as in principal components \citep{bai2009,moon2015}, or proxy the factors by cross-sectional averages of the dependent variable and the regressors \citep{pesaran2006}. In both cases, the standard asymptotic theory relies on $T$ diverging, which is used to estimate the factors and to remove the asymptotic biases induced by heteroskedastic or serially correlated errors. Fixed-$T$ results are available only under additional conditions, such as the rank condition for the pooled common correlated effects estimator discussed below. \citet{westerlund2015} compare both approaches, while \citet{sarafidis2012}, \citet{baiwang2016} and \citet{hsiao2018} provide extensive reviews.

This limitation has given rise to a specific literature on short panels, although the available options are considerably fewer and each faces a specific difficulty when the loadings are correlated with the regressors. Quasi-differencing estimators \citep{ahn2001,ahn2013} eliminate the factors through a transformation whose parameters are estimated jointly with the slopes by GMM. This transformation, however, must be built for the true number of factors, and the number of moment conditions grows rapidly with $T$, which makes identification fragile when few periods are available. Instrumental variable and linear estimators \citep{robertson2015,juodis2018,juodis2022} exploit the factor structure of the regressors to construct instruments, thereby accommodating endogenous regressors and lagged dependent variables, but they also require the number of factors to be known and the strength of their instruments is difficult to assess in short panels. The pooled common correlated effects estimator of \citet{pesaran2006} remains consistent with fixed $T$ provided a rank condition holds \citep{westerlund2019},
but becomes inconsistent when this condition fails and the loadings are correlated with the regressors \citep{westerlund2013}. Finally, in a nonparametric setting, \citet{freyberger2018} establishes identification of models with interactive effects in short panels under conditions that relate the number of periods to the number of factors. In the treatment-effects literature, \citet{callaway2023} identify the average treatment effect on the treated in an interactive fixed effects model with as few as three periods by using time-invariant covariates, and \citet{brown2023} propose a common correlated effects difference-in-differences estimator that is valid for fixed $T$ under a rank condition. With the exception of estimators based on common correlated effects \citep{pesaran2006,brown2023}, which replace knowledge of the number of factors by a rank condition linking it to the number of observed variables, all of these approaches require the number of factors to be known or estimated, and most require it to be smaller than the number of periods. Determining the number of factors is itself difficult in short panels, since the usual information criteria \citep{bai2002} rely on both dimensions being large.

All these approaches treat the dependence between loadings and regressors as a nuisance to be removed through differencing or instruments. Nevertheless, with few periods, that dependence is a source of information. This is the insight of the correlated random effects approach of \citet{mundlak1978} and \citet{chamberlain1984}, which models additive individual effects as functions of the time averages or of the whole path of the regressors, respectively. \citet{altonji2005} and \citet{bester2009} extend this to nonparametric and nonseparable models. The factor literature contains a parallel idea, in which the loadings depend on observable characteristics $z_i$. In characteristic-based factor models, the loadings are fully determined by these characteristics, $\lambda_i=g(z_i)$ \citep{connor2007,connor2012}, whereas \citet{fan2016} allow for an unexplained component, $\lambda_i=g(z_i)+\gamma_i$, where $\gamma_i$ reflects the part of $\lambda_i$ that cannot be explained by $z_i$. The closest conceptual antecedent outside the factor literature is the generalized Mundlak estimator of \citet{arkhangelsky2024}, which adjusts for unobserved group-level heterogeneity through flexible functions of group averages of unit-level variables in cross-sectional data with a binary treatment. Relatedly, \citet{wooldridge2025} shows that the two-way fixed effects estimator is reproduced by a pooled regression that adds unit-specific time averages and period-specific cross-sectional averages. In our setting, the time averages enter with coefficients that change over time through the common factors, and they enter nonparametrically. This article brings the two strands together for fixed-$T$ panels with interactive effects whose loadings are correlated with the regressors. 

The relationship between environmental taxation and productivity in European manufacturing offers a natural illustration of this problem. Whereas the traditional view regards environmental regulation as a cost that depresses productivity, the Porter hypothesis maintains that well-designed regulation may induce innovations whose gains outweigh that cost \citep{porter1991,porter1995}. Following \citet{jaffe1997}, the literature distinguishes three versions of the hypothesis: a \emph{weak} version, under which regulation stimulates innovation; a \emph{strong} version, under which it raises productivity; and a \emph{narrow} version, under which market-based instruments such as taxes are particularly effective in producing these outcomes. Empirical support for the weak version is fairly robust, whereas the evidence on the strong version is mixed across instruments, industries and methods \citep{ambec2013,dechezlepretre2017}. For European manufacturing, environmental taxes have been found to foster innovation and productivity \citep{franco2017,albrizio2017}, although the productivity effect is not always detected \citep{rubashkina2015}. These studies control for unobserved heterogeneity through additive fixed effects. However, energy-intensive industries are both the most heavily taxed and the most exposed to energy shocks, which makes the loadings correlated with the regressor of interest. Moreover, industry-level environmental tax accounts are only available from the late 2000s, which confines the analysis to short panels.

In this context, this article contributes to the literature by developing a novel estimation procedure that models the correlation between loadings and regressors rather than removing it, so the dependence that invalidates standard estimators becomes the source of identification. To this end, we generalise the approach of \citet{mundlak1978} by decomposing the loadings into an unknown smooth function of the time averages of the regressors, which captures the entire correlation between them, and an idiosyncratic component that is mean-independent of their whole path, i.e., $\lambda_i=g(\overline{x}_i)+\gamma_i$, where $\overline{x}_i=T^{-1}\sum_{t=1}^Tx_{it}$ and $E(\gamma_i|x_{i1},\ldots,x_{iT})=0$, which nests the linear projection $\lambda_i=\psi\overline{x}_i+\gamma_i$ as a special case. This flexibility is not a mere technical refinement but a necessity in empirical settings such as the one above, where exposure to energy shocks may be negligible for lightly taxed industries and rise steeply for the most energy-intensive ones, a pattern that Mundlak's linear projection cannot capture. A related point has been made for state-dependent local projections, where linear interactions between the shock and the state generally recover only a projection on a nonlinear state-dependent response, which motivates a sieve treatment of the state dependence \citep{David_Giacomuni_Jiao_Wang2026}. Under this specification, the interactive effects model becomes a partially linear panel regression, which we estimate by a sieve projection on the time averages followed by pooled least squares. The resulting estimator has a simple closed form structure. More precisely, the model implies $E(y_{it}\mid x_{i1},\ldots,x_{iT},F)=x_{it}^\top\beta+h_t(\overline{x}_i)$ with $h_t(\cdot)=g(\cdot)^\top f_t$, and the estimator treats each $h_t$ as an unrestricted additive function. It is therefore a period-specific version of the partially linear estimators of \citet{robinson1988} and \citet{donald1994}, with the time averages of the regressors as conditioning variables. The factor structure motivates the restriction but is not imposed in estimation. With a linear sieve, the estimator is numerically identical to a two-way fixed effects regression augmented with interactions between the time averages and period indicators, a specification that is common in applied work (Remark~\ref{rem:uses}). 
Relative to that practice and to the correlated random effects literature, the approach offers three advantages. First, it provides an identification argument for interactive effects in very short panels, since a Mundlak restriction on the loadings turns the factor model into a partially linear model with period-specific nuisance functions. Second, it has the simple structure of a single least squares regression. Neither the factors nor their number need to be specified or estimated, the number of factors may exceed the number of periods, and the only tuning parameter is the number of basis functions. Third, it comes with a fixed-$T$ inference theory whose rate and normalisation do not depend on how much of the loadings the regressors explain.

This approach is related to the projection-based estimator of \citet{keilbar2025}, which builds on the projected principal components of \citet{fan2016} and already removes, period by period, the space spanned by a sieve basis in time-invariant variables, in panels where both $N$ and $T$ diverge and the loadings depend on observable characteristics distinct from the regressors. The present paper departs from that work in two respects. First, the conditioning variables are the time averages of the regressors themselves, so that the correlation between loadings and regressors is modelled directly in the spirit of \citet{mundlak1978}. Second, and more importantly, the analysis is conducted with a fixed number of periods, which considerably simplifies inference. When $T$ diverges, the rate of convergence and the limiting distribution change with the relative size of the idiosyncratic loadings, so that valid inference must rely on a cross-sectional bootstrap \citep{kapetanios2008}. With $T$ fixed, a single unit-level score accounts for both the unexplained loading and the idiosyncratic error, including their dependence across periods. The paper is also related to \citet{phillips2024}, who propose a fixed-$T$ estimator that replaces the loadings by a linear Mundlak-Chamberlain projection on the regressors of all periods and is computed iteratively, alternating a least squares step for the slopes with an eigenvalue decomposition for the loadings. Their restriction is linear in the whole regressor path, whereas our estimator has a closed form and does not require the number of factors. Unlike projected principal components, our estimator leaves the low-rank structure of the common component unrestricted, which is what makes the estimation procedure independent of the number of factors.

The main result of this paper shows that these complications disappear when $T$ is fixed. The estimator is $\sqrt N$-consistent and asymptotically normal with mean zero, whether the regressors explain the loadings fully or only partially. The variance of the idiosyncratic loadings changes the sandwich covariance, but neither the rate nor the normalisation, so the same cluster-robust plug-in variance estimator applies at every loading strength, including zero, and requires neither resampling nor knowledge of how strongly loadings and regressors are correlated. We further show that plug-in coverage is uniform over the scale of the unexplained loadings when the remaining primitives are held fixed. Three further results complete the theoretical contribution. First, the conditional mean of the regressors given their time average may vary over time, so that the estimator accommodates trending regressors, which the classical Mundlak formulation rules out. Second, when the loadings are fully explained by the regressors and the errors are spherical, the estimator attains the semiparametric efficiency bound of \citet{chamberlain1992} in the model with unrestricted period-specific nuisance functions. Finally, we establish the validity of a wild multiplier bootstrap at the unit level and discuss the extension to dependence within groups, such as industries in the same country, under group-level exogeneity conditions. Appendix~D presents a feasible GLS version of the estimator in deviations from unit means, which weights the periods by an estimate of the within-unit covariance of the composite error and remains invariant to additive unit effects. We nevertheless recommend the unweighted estimator, because it is efficient when the regressors explain the loadings fully and the errors are spherical, weighting is guaranteed to improve on it only when the within-unit covariance does not depend on the regressors, and it requires no first-step estimate of the weight.

Simulations show that these properties hold in small samples. In every design, the RMSE of the proposed estimator decreases at the $\sqrt N$ rate, and its plug-in and bootstrap intervals have close-to-nominal coverage already for moderate $N$. By contrast, the linear Mundlak estimator is biased when the loadings depend nonlinearly on the time averages, and the pooled CCE estimator is less precise unless the idiosyncratic part of the loadings is large and $T$ is not too small.

The empirical application revisits the Porter hypothesis, according to which environmental regulation may raise productivity by inducing innovation \citep{porter1995}, using country-industry data for 18 European Union member states over 2008--2021. Industry-level tax data cover only a short span, and the industries that pay the highest environmental taxes are also those most exposed to energy shocks, so this is precisely the setting for which the method is designed. Existing studies for European manufacturing rely on additive fixed effects and reach conflicting conclusions \citep{rubashkina2015,franco2017,albrizio2017}. Once the heterogeneous exposure of industries to common shocks is accounted for, the estimated association between environmental taxes and labour productivity is small and not significant under any specification or inference procedure. The intervals, however, are compatible with productivity effects of moderate size and either sign, and the point estimate changes sign when the chemical industry is excluded. The data therefore do not determine the sign of the conditional association and provide no evidence for either the traditional view or the strong version of the Porter hypothesis, in line with \citet{rubashkina2015}.

Section~\ref{sec:modelo} sets out the econometric model and the estimator, and Section~\ref{sec:estimacion} derives its asymptotic theory. Section~\ref{sec:mc} reports the Monte Carlo evidence, Section~\ref{sec:aplicacion} presents the empirical application, and Section~\ref{sec:conclusiones} concludes. Proofs are gathered in Appendix~A, Appendix~B describes the data, Appendix~C provides additional simulation results, and Appendix~D presents a weighted version of the estimator.

\section{Econometric model and estimation procedure}\label{sec:modelo}

We consider the interactive fixed effects panel model
\begin{equation}\label{eq:ife}
y_{it} = x_{it}^\top\beta + \lambda_i^\top f_t + u_{it}, \qquad i=1,\dots,N,\quad t=1,\dots,T,
\end{equation}
where $x_{it}$ is a $Q\times 1$ vector of regressors, $f_t$ is a $K\times 1$ vector of common factors, $\lambda_i$ contains the corresponding factor loadings that collect the intensity with which each unit responds to the common shocks, and $u_{it}$ is an idiosyncratic error. The factors, the loadings, and the error term $u_{it}$ are unobserved, and the number of factors $K$ does not depend on $N$ or $T$. Further, the factor loadings are allowed to be correlated with the regressors, so that $\lambda_i^{\top}f_t$ cannot be absorbed into the error term. 

When the loadings are correlated with the regressors, a natural approach, discussed by \citet{bai2009}, is to project them linearly on the time averages of the regressors, $\lambda_i = \psi \overline{x}_i + \gamma_i$. However, this specification is restrictive as it forces exposure to the common shocks to vary linearly with the average level of the regressors, whereas it is often negligible below a certain level and increases sharply above it. To accommodate such patterns, we propose a nonparametric Mundlak device,
\begin{equation}\label{eq:mundlak}
\lambda_i = g(\overline{x}_i) + \gamma_i, \qquad E(\gamma_i | x_{i1},\dots,x_{iT}, f_1,\ldots,f_T) = 0,
\end{equation}
where $g(\cdot)=(g_1(\cdot),\dots,g_K(\cdot))^\top$ is a vector of unknown smooth functions that captures the part of the loadings that is explained by the regressors, while $\gamma_i$ collects the remaining heterogeneity that is assumed to be mean-independent of the entire path of the regressors. Since nonparametric estimation of a function of $Q$ variables becomes increasingly imprecise as $Q$ grows, each $g_k(\cdot)$ is assumed to be additive, i.e., $g_k(\overline{x}_i)=\sum_{q=1}^Q g_{kq}(\overline{x}_{i,q})$, where $\overline{x}_{i,q}$ is the $q$-th component of $\overline{x}_i$. 

Substituting \eqref{eq:mundlak} into \eqref{eq:ife},
\begin{equation}\label{eq:plm}
y_{it} = x_{it}^\top\beta + g(\overline{x}_i)^\top f_t + \gamma_i^\top f_t + u_{it},
\end{equation}
or, in matrix form for each $t$, $y_t = X_t\beta + G(\overline X)f_t + \Gamma f_t + u_t$, where $G(\overline X)$ is the $N\times K$ matrix with rows $g(\overline{x}_i)^\top$ and $\Gamma$ stacks the $\gamma_i^\top$. As an extension, $g(\cdot)$ may also depend on time-invariant characteristics, $Z_i$, but that is beyond the scope of this paper.

Our primary objective is the consistent estimation of the slope parameters $\beta$, which requires removing the part of the interactive effects that is correlated with the regressors. If $G(\overline{X})$ were known, and assuming that the inverses are properly defined, it would suffice to project each cross-section onto the orthogonal complement of its column space, obtaining
\begin{equation}\label{eq:ols_g}
\widehat{\beta}_G=\left\{\sum_{t=1}^TX_t^{\top}[I_N-P(\overline{X})]X_t\right\}^{-1}\sum_{t=1}^{T}X_t^{\top}[I_N-P(\overline{X})]y_t,
\end{equation}
where $P(\overline{X})=G(\overline{X})[G(\overline{X})^{\top}G(\overline{X})]^{-1}G(\overline{X})^{\top}$ and the identity matrix $I_N$ are $N\times N$ matrices. 

In practice, $G(\overline{X})$ is unknown, and we do not estimate it. Instead, we project out a space that contains its columns up to an approximation error, spanned by sieve basis functions in the time averages. This space depends neither on the factors nor on their number, so that $\beta$ can be estimated consistently by least squares without estimating either the factors or the loadings. Because this space is larger than the column space of $G(\overline{X})$, the resulting estimator does not target $\widehat\beta_G$ and has a different asymptotic variance, so $\widehat\beta_G$ serves only as an infeasible benchmark in Section~\ref{sec:mc}. More precisely, let $\{\phi_\ell\}_{\ell\ge1}$ be a sequence of basis functions, such as B-splines, polynomials or Fourier series. For each $k\le K$ and $q\le Q$, each additive component of the loadings is approximated as
\begin{equation}\label{eq:sieve}
g_{kq}(x) = \sum_{\ell=1}^{J} b_{\ell,kq}\,\phi_\ell(x) + R_{kq}(x),
\end{equation}
where $\phi_{\ell}(\cdot)$ are the sieve basis functions, $b_{\ell,kq}$'s are the sieve coefficients, $R_{kq}(\cdot)$ is the approximation error and $J=J_N$ is the number of basis functions, which grows slowly as $N\to\infty$. This approximation is particularly well suited to our problem since the unknown functions turn into finite-dimensional linear objects. Therefore, the systematic part of the loadings lies, up to $R_{kq}(\cdot)$, in a space spanned by observable regressors and its accuracy depends only on a single tuning parameter, $J$, and on the smoothness of the target function. When the $r$th derivative of $g_{kq}(\cdot)$ satisfies a H\"older condition of order $\zeta$, B-spline and polynomial bases attain a uniform approximation error of order $J^{-(r+\zeta)}$ \citep{chen2007}, so that smoother loadings require fewer basis functions. 

For each unit, let $\phi(\overline{x}_i)=(1,\phi_1(\overline{x}_{i1}),\ldots,\phi_J(\overline{x}_{i1}),\ldots,\phi_1(\overline{x}_{iQ}),\ldots,\phi_J(\overline{x}_{iQ}))^\top$ be the $(1+JQ)\times 1$ vector that stacks a constant and the basis functions evaluated at the time averages, and let $\Phi(\overline{X})=(\phi(\overline{x}_1),\ldots,\phi(\overline{x}_N))^{\top}$ be the corresponding $N\times(1+JQ)$ matrix.\footnote{Since a complete B-spline basis sums to one, the basis of each component excludes the constant function (with cubic B-splines, one element is dropped), and a single constant is added to $\Phi(\overline X)$. Hence $\Phi(\overline X)$ has full column rank. With cubic B-splines and $m$ interior knots, the complete basis of each component has $m+4$ elements, one of which is dropped, so that $J=m+3$ is the number of columns per regressor, excluding the intercept. Hence, $\Phi(\overline{X})$ has $L_N=1+JQ$ linearly independent columns. With $J=3$ there are no interior knots, and each additive component is a cubic polynomial. Rescaling the basis does not change its span, and therefore the estimator, but it matters for the eigenvalue condition in Assumption \ref{a:sieve}(i).} Stacking (\ref{eq:sieve}) across units and factors gives
\begin{equation}\label{eq:Gsieve}
G(\overline X) = \Phi(\overline X)\,B + R(\overline X),
\end{equation}
where $B$ is the $(1+JQ)\times K$ matrix of sieve coefficients and $R(\overline X)$ is the $N\times K$ matrix whose $(i,k)$ element is $\sum_{q=1}^Q R_{kq}(\overline x_{i,q})$.

Substituting (\ref{eq:Gsieve}) into the matrix form of (\ref{eq:plm}) we obtain, for each period,
\begin{equation}\label{eq:plmG}
y_t=X_t\beta+\Phi(\overline{X})Bf_t+R(\overline{X})f_t+\upsilon_t,
\end{equation}
where $X_t=(x_{1t},\ldots,x_{Nt})^{\top}$ is the $N\times Q$ matrix of regressors and the composite error $\upsilon_t=\Gamma f_t+u_t$ gathers the idiosyncratic part of the interactive effects, with $\Gamma=(\gamma_1,\ldots,\gamma_N)^{\top}$ being the $N\times K$ matrix of unexplained factor loadings and $u_t=(u_{1t},\ldots,u_{Nt})^{\top}$ the $N\times 1$ vector of idiosyncratic disturbances. 

The unobserved term $\lambda_i^{\top}f_t$ has then been split into three components: a part that lies in the space spanned by the basis functions of the time averages, $\Phi(\overline{X})Bf_t$; an approximation error, $R(\overline{X})f_t$, which vanishes as $J$ grows; and a part that is uncorrelated with the regressors, $\Gamma f_t$. Since only the first component is a source of inconsistency, the estimation strategy consists in eliminating it before regressing $y_t$ on $X_t$. Following the projection idea of \citet{keilbar2025}, this is achieved by projecting each cross-section onto the orthogonal complement of the column space of $\Phi(\overline{X})$. Let
\begin{equation}
P_\Phi = \Phi(\overline X)\left[\Phi(\overline X)^\top \Phi(\overline X)\right]^{-1}\Phi(\overline X)^\top.
\end{equation}
Pre-multiplying the matrix form of \eqref{eq:plmG} by $M_\Phi = I_N - P_\Phi$ removes $\Phi(\overline X)Bf_t$, and we obtain
\begin{equation}
M_\Phi y_t = M_\Phi X_t\beta + M_\Phi\big[R(\overline X)f_t + \Gamma f_t + u_t\big],\qquad t=1,\dots,T,
\end{equation}
since $M_\Phi\Phi(\overline X)=0$. Then, the resulting pooled least-squares estimator of $\beta$ is of the form
\begin{equation}\label{eq:beta}
\widehat\beta = \left(\sum_{t=1}^T X_t^\top M_\Phi X_t\right)^{-1}\sum_{t=1}^T X_t^\top M_\Phi\, y_t .
\end{equation}

The estimator \eqref{eq:beta} is straightforward to compute. It amounts to partialling out the basis functions $\Phi(\overline{X})$ from both $y_t$ and $X_t$ in each period and then running a pooled least squares regression of the resulting residuals across the $T$ periods. The procedure involves no iterations and requires estimating neither the factors nor the loadings. Further, $K$ need not be known or estimated, and none of the assumptions below restricts it relative to $T$. Finally, time effects are eliminated as long as the basis spans the constant functions, as B-splines and polynomials do. The following remark shows that the estimator is a partially linear regression with period-specific nuisance functions and that, when the basis spans linear functions of the time averages, it removes additive unit effects exactly and nests a two-way fixed effects regression.

\begin{remark}[Partially linear representation and two-way fixed effects]\label{rem:uses}
Equations \eqref{eq:ife}--\eqref{eq:mundlak} and Assumption~\ref{a:exo} below imply
\begin{equation}\label{eq:cm}
E(y_{it}\mid x_{i1},\ldots,x_{iT},F)=x_{it}^\top\beta+h_t(\overline{x}_i),\qquad h_t(\cdot)=g(\cdot)^\top f_t .
\end{equation}
Since the sieve coefficients of the projection in \eqref{eq:beta} are unrestricted in each period, $\widehat\beta$ is also the least squares estimator in the larger model in which $h_1,\ldots,h_T$ are unrestricted additive functions. 
In sieve terms, \eqref{eq:Gsieve} implies that the matrix of period-specific coefficients $(Bf_1,\ldots,Bf_T)=BF$ has rank at most $K$. The estimator \eqref{eq:beta} does not impose this restriction, which is what makes it free of $K$. The restriction is informative only when $\operatorname{rank}(BF)<T$, in particular when $K<T$.

Suppose that the span of the basis contains the linear functions of each component of $\overline{x}_i$, so that each column of $\overline X$ lies in the column space of $\Phi(\overline X)$. This holds for cubic B-splines with an intercept, since dropping one element of each complete basis and adding a constant leaves the spline space unchanged. Then $\sum_{t=1}^TM_\Phi X_t=T\,M_\Phi\overline X=0$. For any $\alpha\in\mathbb R^N$, $\sum_{t=1}^TX_t^\top M_\Phi\alpha=(M_\Phi\sum_{t=1}^TX_t)^\top\alpha=0$, so adding a time-invariant term $\alpha_i$ to every $y_{it}$ leaves $\widehat\beta$ unchanged. Equivalently, the pooled residualised regressors are orthogonal to the unit indicators. By the Frisch--Waugh--Lovell theorem, adding unit fixed effects to the period-specific projections therefore does not change $\widehat\beta$. For the linear basis $[1,\overline{x}_i^\top]$, the period-specific projection is a regression with period effects and period-specific coefficients on $\overline{x}_i$. Hence the linear Mundlak estimator coincides with the two-way fixed effects estimator from a regression that also includes the interactions $\overline{x}_{i,q}\,\mathbf 1\{t=s\}$, $q\le Q$, $s=2,\ldots,T$.
\end{remark}
\section{Asymptotic properties}\label{sec:estimacion}

This section establishes the asymptotic properties of the proposed estimator for $\beta$ when $T$ is fixed and $N\to\infty$. Before stating the assumptions, we introduce the function class in which the loadings lie and a decomposition of the regressors that determines the form of the limiting distribution. Proofs are given in the Appendix.

\subsection{Setup and assumptions}\label{sec:assumptions}

\emph{Notation}: For two positive sequences, $a_N\lesssim b_N$ means that $a_N\le Cb_N$ for some constant $C>0$ and all sufficiently large $N$. For a matrix $A$, $\|A\|_F=\operatorname{tr}^{1/2}(A^\top A)$ is the Frobenius norm and $\lambda_{\min}(A)$, $\lambda_{\max}(A)$ its extreme eigenvalues; $\|v\|$ is the Euclidean norm of a vector. All limits are taken as $N\to\infty$ with $T$ fixed. The factors $F=(f_1,\ldots,f_T)$ are treated as fixed, so that all results hold conditionally on their realisation. In particular, they may display trends, breaks or any degree of persistence. 

For each period, we write $x_{it}=m_t(\overline{x}_i)+\widetilde{\xi}_{it}$, with $m_t(\overline{x}_i)=E(x_{it}|\overline{x}_i)$, so that $\widetilde{\xi}_{it}$ is the part of the regressors that is not predictable from their time average and $E(\widetilde{\xi}_{it}|\overline{x}_i)=0$. When the distribution of $(x_{i1},\ldots,x_{iT})$ is exchangeable over time, as in the classical Mundlak setting \citep{mundlak1978,chamberlain1984}, $m_t(\overline{x}_i)=\overline{x}_i$ and $\widetilde{\xi}_{it}$ reduces to the familiar within deviation $x_{it}-\overline{x}_i$. Allowing $m_t$ to vary across periods accommodates trending regressors and regressors whose sensitivity to the common factors changes over time. The limiting distribution of the estimator involves the matrices
\begin{gather}\label{eq:V}
V_{\widetilde\xi}=\frac1T\sum_{t=1}^T E\big[\widetilde\xi_{it}\widetilde\xi_{it}^\top\big],\qquad
V_\Gamma=\frac1{T^2}\sum_{t,s=1}^T E\big[\widetilde\xi_{it}\widetilde\xi_{is}^\top(\gamma_i^\top f_t)(\gamma_i^\top f_s)\big],\\
V_u=\frac1{T^2}\sum_{t,s=1}^T E\big[\widetilde\xi_{it}\widetilde\xi_{is}^\top u_{it}u_{is}\big],\notag
\end{gather}
where $V_{\widetilde\xi}$ measures the identifying variation in the regressors, while $V_\Gamma$ and $V_u$ capture the noise generated by the unexplained loadings and by the idiosyncratic errors, respectively. Because $T$ is fixed, each is a finite average of second moments and no condition on the temporal dependence of the data is needed for them to exist.

\begin{definition}\label{def:holder} Let $\mathcal G$ be the class of additive functions $h(x)=\sum_{q=1}^Q h_q(x_q)$ whose components satisfy the Hölder condition $|h_q^{(r)}(s)-h_q^{(r)}(s')|\le L|s-s'|^{\zeta}$ for some $L>0$, an integer $r\ge0$ and $0<\zeta\le1$, where $h_q^{(r)}$ is the $r$-th derivative.\end{definition}

The smoothness index ($r+\zeta$) governs the accuracy of the sieve approximation. For B-splines or polynomials on a compact support, the uniform approximation error of a function in $\mathcal{G}$ based on $J$ terms is of order $J^{-(r+\zeta)}$ \citep{newey1997,chen2007}. Since the analysis involves squared approximation errors, the assumptions below are stated in terms of $\kappa=2(r+\zeta)$.

We now state the assumptions under which the asymptotic results are derived.

\begin{assumption}[Sampling]\label{a:iid} 
The vectors $\{(x_{i1},\dots,x_{iT},\lambda_i,u_{i1},\dots,u_{iT})\}_{i=1}^N$ are independent and identically distributed across units, with $E\|x_{it}\|^4+E\|\lambda_i\|^4+E(u_{it}^4)<\infty$ for all $t$. Moreover, $\overline{x}_i$ has compact support, and $E(\|x_{it}\|^2|\overline{x}_i)\leq C$, $E(u_{it}^2| x_{i1},\dots,x_{iT})\le C$ and $E(\|\gamma_i\|^2| x_{i1},\dots,x_{iT})\le C$ for some constant $C$.
\end{assumption}

\begin{assumption}[Strict exogeneity]\label{a:exo} $E(u_{it}| x_{i1},\dots,x_{iT},\lambda_i,F)=0$ for all $i$ and $t$.\end{assumption}

\begin{assumption}[Mundlak device]\label{a:mund} \hfill
\begin{itemize}
\item[(i)] $\lambda_i=g(\overline{x}_i)+\gamma_i$, with each $g_k\in\mathcal G$ and $E(\gamma_i|x_{i1},\dots,x_{iT},F)=0$.
\item[(ii)] For each $t$, each component of $m_t(\cdot)$ belongs to $\mathcal G$.
\end{itemize}
\end{assumption}
\begin{assumption}[Sieve]\label{a:sieve}\hfill
\begin{itemize}
\item[(i)] There are constants $0<c_{\min}<c_{\max}<\infty$ such that, with probability approaching one, $c_{\min}<\lambda_{\min}(N^{-1}\Phi^\top\Phi)\le\lambda_{\max}(N^{-1}\Phi^\top\Phi)<c_{\max}$, and $\max_{\ell,q}E[\phi_\ell(\overline x_{i,q})^2]<\infty$. 
\item[(ii)] The additive components of $g_k$ and of $m_t$ admit bounded coefficients for which the approximation error in \eqref{eq:sieve} satisfies $\sup_x|R(x)|^2=O(J^{-\kappa})$, with $\kappa=2(r+\zeta)>1$. 
\item[(iii)] $J\to\infty$, $J/N\to0$ and $\sqrt N\,J^{-\kappa}\to0$.
\end{itemize}
\end{assumption}

\begin{assumption}[Identifying variation]\label{a:id} $V_{\widetilde\xi}$ is finite and positive definite.\end{assumption}

Assumption~\ref{a:iid} restricts the cross-section, so that within each unit the regressors, the loadings and the errors may display any form of temporal dependence, heteroskedasticity or non-stationarity. The compact support of the time averages is the usual requirement for uniform sieve approximation, and the bounds on the conditional second moments serve to control the noise that remains after the projection. Assumption~\ref{a:exo} is the usual strict exogeneity in fixed-$T$ panels and excludes dynamic models. Assumption~\ref{a:mund}(i) carries the identifying content of the model, since it requires the part of the loadings not explained by the time averages to be uncorrelated with the path of the regressors. The linear Mundlak--Chamberlain projection discussed by \citet{bai2009} is a special case of this condition. Part (ii) generalises the exchangeable case, $m_t(\overline{x}_i)=\overline{x}_i$ and allows for trending regressors. Assumption~\ref{a:sieve} collects standard conditions for sieve methods, which hold for suitably normalised B-spline or polynomial bases on a compact support \citep{fan2016}, and ensures through $\sqrt{N}J^{-\kappa}\to0$ that the approximation bias is negligible at the $\sqrt{N}$ rate. This condition only requires $J$ to grow faster than $N^{1/(2\kappa)}$ and it holds for the MSE-optimal rate $J\asymp N^{1/(\kappa+1)}$, which cross-validation targets, whenever $\kappa>1$ (i.e., whenever $r+\zeta>1/2$). Hence, no undersmoothing is required. Finally, Assumption~\ref{a:id} plays the same role as the fixed effects requirement that the regressors vary within units. It rules out regressors that are, in every period, additive functions of their time averages, and can be assessed in practice through the $R^2$ of the regressions of $x_{it}$ on $\Phi(\overline{X})$, which must be bounded away from one.
 
\begin{remark}
Assumption \ref{a:mund} requires $E(\lambda_i|x_{i1},\ldots,x_{iT},F)=g(\overline{x}_i)$, which extends the classical correlated random effects restriction of \citet{mundlak1978} and \citet{chamberlain1984} to factor loadings. Units with the same time averages may thus differ in their exposure to the common shocks, as long as these differences have zero mean given the whole path of their regressors. The sieve absorbs the part of the loadings that depends on the averages, and the slope is identified by the variation of $x_{it}$ around $m_t(\overline{x}_i)$, as required by Assumption \ref{a:id}, so that identification does not require $g(\cdot)$ to be non-constant. The restriction is therefore more natural when exposure depends on the level of the regressors rather than on their dynamics, and it rules out, for instance, loadings that depend on the direction in which the regressors change over the sample period.
\end{remark}

\subsection{Limiting distribution}

Substituting \eqref{eq:Gsieve} into \eqref{eq:beta} and using $M_\Phi\Phi(\overline X)=0$, the estimator admits the representation
\begin{equation}\label{eq:rep}
\widehat\beta-\beta = \left(\frac{1}{NT}\sum_{t=1}^T X_t^\top M_\Phi X_t\right)^{-1}\frac{1}{NT}\sum_{t=1}^T X_t^\top M_\Phi\big[R(\overline X)f_t+\Gamma f_t+u_t\big],
\end{equation}
where it can be seen that the systematic part of the loadings has been eliminated by the projection, and three terms remain on the right-hand side of (\ref{eq:rep}). The first is driven by the sieve approximation error $R(\overline{X})$, but it is asymptotically negligible at the $\sqrt{N}$ rate since, as shown in the Appendix, it splits into a term with zero conditional mean, of order $N^{-1/2}J^{-\kappa/2}$, and a product of the approximation errors of $g(\cdot)$ and $m_t(\cdot)$, of order $J^{-\kappa}$. The other two arise from the unexplained loadings, $\Gamma f_t$, and from the idiosyncratic errors, $u_t$. Both are mean-independent of the whole path of the regressors and therefore do not bias the estimator, but they determine its variability. After the projection, $M_\Phi X_t$ approximates the deviations $\widetilde\xi_t$, so the leading term in (\ref{eq:rep}) is a cross-sectional average of the unit-level contributions $T^{-1}\sum_{t=1}^T\widetilde{\xi}_{it}(\gamma_i^{\top}f_t+u_{it})$. These contributions are independent across units and have mean zero, while any form of temporal dependence within the unit affects only its variance and requires no further restriction. The main result of the paper exploits this structure to derive the limiting distribution of $\widehat{\beta}$ using a central limit theorem for $T$ fixed and $N\to\infty$.

\begin{theorem}\label{th:clt} Under Assumptions~\ref{a:iid}--\ref{a:id}, for $T$ fixed and $N\to\infty$,
\begin{equation}\label{eq:clt}
\sqrt N\,(\widehat\beta-\beta)\xrightarrow{d} N\!\left(0,\; V_{\widetilde\xi}^{-1}(V_\Gamma+V_u)V_{\widetilde\xi}^{-1}\right).
\end{equation}
\end{theorem}

Theorem~\ref{th:clt} exhibits three features worth highlighting. First, the estimator converges at the $\sqrt{N}$-rate regardless of the variance of the idiosyncratic loadings $\gamma_i$. This contrasts with the large-$T$ setting, in which the rate ranges between $\sqrt{NT}$ and $\sqrt{N}$ depending on how that variance scales with $T$ \citep{keilbar2025}. Second, the limiting distribution is centred at zero. Unlike the principal components estimator \citep{bai2009}, heteroskedastic or serially correlated errors do not give rise to asymptotic bias terms, so no bias correction is needed. Third, the variance of $\gamma_i$ affects the asymptotic covariance through $V_{\Gamma}$, but neither the rate nor the normalisation. In particular, when $\gamma_i\equiv0$, $V_{\Gamma}=0$ and the covariance reduces to $V_{\widetilde{\xi}}^{-1}V_uV_{\widetilde{\xi}}^{-1}$, so that the same feasible procedure applies at each loading strength, including zero. These statements are pointwise, in the sense that they hold for each fixed data-generating process and realised factor path. Uniformity over classes of laws requires additional conditions. Without uniform bounds on higher moments, for instance, errors that are nonzero with a probability that vanishes with $N$ can make the sample sandwich degenerate with non-negligible probability, while the population score variance remains positive. Corollary \ref{cor1} below establishes uniform coverage over the scale of the unexplained loadings when the remaining primitives are held fixed.

\begin{remark}\label{rem:esf} If the loadings are fully explained by the nonparametric part, $\gamma_i\equiv0$, then $V_\Gamma=0$ and the asymptotic variance reduces to $V_{\widetilde\xi}^{-1}V_uV_{\widetilde\xi}^{-1}$. If, in addition, the errors are conditionally homoskedastic, $E(u_{it}^2|\widetilde\xi_{i1},\dots,\widetilde\xi_{iT})=\sigma^2$, and serially uncorrelated, $E(u_{it}u_{is}|\widetilde\xi_{i1},\dots,\widetilde\xi_{iT})=0$ for $t\ne s$, only the diagonal terms of $V_u$ are non-zero, $V_u=\sigma^2T^{-1}V_{\widetilde\xi}$, and
\begin{equation}\label{eq:esf}
\sqrt N(\widehat\beta-\beta)\xrightarrow{d}N\big(0,\;\sigma^2T^{-1}V_{\widetilde\xi}^{-1}\big),
\end{equation}
which has the form of the variance of the within estimator and coincides with it when $m_t(\overline{x}_i)=\overline{x}_i$.
\end{remark}

In the spherical case of Remark~\ref{rem:esf}, $\widehat\beta$ is semiparametrically efficient in the model with unrestricted period-specific nuisance functions. Suppose that $\gamma_i\equiv0$ and $E(u_iu_i^{\top}|x_{i1},\ldots,x_{iT})=\sigma^2I_T$, and consider the partially linear model $y_{it}=x_{it}^{\top}\beta+h_t(\overline{x}_i)+u_{it}$, in which the nuisance functions $h_1,\ldots,h_T\in\mathcal{G}$ are unrestricted across periods. Model \eqref{eq:plm} is the submodel with $h_t(\overline{x}_i)=g(\overline{x}_i)^{\top}f_t$. For the $\sqrt N$ normalisation, the efficiency bound of \citet{chamberlain1992} for $\beta$ in the larger model is the inverse of
\begin{equation}
\mathcal J_0=\frac{1}{\sigma^2}\sum_{t=1}^T\inf_{h_t\in\mathcal G}E\Big\{[x_{it}-h_t(\overline{x}_i)][x_{it}-h_t(\overline{x}_i)]^\top\Big\}=\frac{1}{\sigma^2}\sum_{t=1}^T E\big[\widetilde\xi_{it}\widetilde\xi_{it}^\top\big]=\frac{T}{\sigma^2}V_{\widetilde\xi},
\end{equation}
where the second equality uses that, by Assumption~\ref{a:mund}(ii), the infimum is attained at $h_t=m_t$. Since $\mathcal J_0^{-1}=\sigma^2T^{-1}V_{\widetilde\xi}^{-1}$ coincides with the variance in \eqref{eq:esf}, the estimator attains the bound in the model with unrestricted period-specific additive nuisance functions. 
When $\operatorname{rank}(BF)<T$, the factor structure restricts these functions further, so the efficiency bound of the restricted model, with $F$ and $K$ unknown, is weakly smaller. We do not derive it here. Any estimator that exploits this restriction, for instance through reduced-rank regression on the period-specific projections or projected principal components as in \citet{fan2016}, would require the number of factors to be specified or estimated. In short panels, where $K$ is difficult to determine, we regard robustness to the number of factors as the more relevant property.

\begin{remark}[Within-group dependence]\label{rem:grupos} In many applications, units are naturally grouped (e.g., industries in the same country or firms in the same sector) and may be affected by group-specific shocks that are not captured by the common factors. Suppose that the $N$ units are partitioned into $G_N\to\infty$ groups $\mathcal{C}_1,\ldots,\mathcal{C}_{G_N}$ of uniformly bounded size, which are independent of each other but allow for arbitrary dependence within each group. Because the proof conditions on the regressors of all units, the unit-level restrictions must then be strengthened to the group level. For every unit $i$ in group $d$, we require $E(\widetilde{\xi}_{it}|\{\overline{x}_j\}_{j\in\mathcal{C}_d})=0$, $E(\gamma_i|\{x_{j1},\ldots,x_{jT}\}_{j\in\mathcal{C}_d},F)=0$ and $E(u_{it}|\{x_{j1},\ldots,x_{jT},\lambda_j\}_{j\in\mathcal{C}_d},F)=0$, together with the moment bounds of Assumption \ref{a:iid} conditional on the same group information. Under these conditions, the bounds of Lemma \ref{lem:proj} hold with the constant multiplied by the maximal group size, the group scores $S_d=\sum_{i\in\mathcal{C}_d}\chi_i$ are independent with mean zero, and Theorem \ref{th:clt} continues to hold with $V_{\Gamma}+V_u$ replaced by $\Omega_G=\lim_{N\to\infty}N^{-1}\sum_{d=1}^{G_N}E(S_dS_d^{\top})$, provided this limit exists. Without the group-level restrictions, an industry's error may have mean zero given its own history but not given the history of another industry in the same country, and the country-clustered intervals should then be read as a sensitivity check.
\end{remark}

\subsection{Inference and bootstrap}

Inference based on Theorem~\ref{th:clt} only requires a consistent estimator of the sandwich matrix. This task is simplified by the fact that its center is the variance of a unit-level score,
\begin{equation}
V_\Gamma+V_u=E\big(\chi_i\chi_i^\top\big),\qquad \chi_i=\frac1T\sum_{t=1}^T\widetilde\xi_{it}\big(\gamma_i^\top f_t+u_{it}\big),
\end{equation}
which depends on $\gamma_i$, $f_t$ and $u_{it}$ only through the composite error $\upsilon_{it}=\gamma_i^{\top}f_t+u_{it}$, so that none of these components needs to be recovered separately. Let $\widehat\xi_{it}$ denote row $i$ of $M_\Phi X_t$ and $\widehat\upsilon_{it}$ element $i$ of $M_\Phi(y_t-X_t\widehat\beta)$. Because $M_\Phi$ removes $G(\overline X)f_t$ up to an approximation error, $\widehat{\xi}_{it}$ and $\widehat{\upsilon}_{it}$ are natural estimators of $\widetilde{\xi}_{it}$ and $\upsilon_{it}$, respectively. We therefore define
\begin{gather}\label{eq:Vhat}
\widehat V_{\widetilde\xi}=\frac1{NT}\sum_{i=1}^N\sum_{t=1}^T\widehat\xi_{it}\widehat\xi_{it}^\top,\qquad
\widehat \chi_i=\frac1T\sum_{t=1}^T\widehat\xi_{it}\widehat\upsilon_{it},\qquad
\widehat\Omega=\frac1N\sum_{i=1}^N\widehat \chi_i\widehat \chi_i^\top,\qquad
\widehat V=\widehat V_{\widetilde\xi}^{-1}\,\widehat\Omega\,\widehat V_{\widetilde\xi}^{-1}.
\end{gather}

\begin{proposition}\label{prop:var} 
Under Assumptions~\ref{a:iid}--\ref{a:id} and $J^2/N\to0$, $\widehat V_{\widetilde\xi}\xrightarrow{p}V_{\widetilde\xi}$, $\widehat\Omega\xrightarrow{p}V_\Gamma+V_u$ and $\widehat V\xrightarrow{p}V_{\widetilde\xi}^{-1}(V_\Gamma+V_u)V_{\widetilde\xi}^{-1}$. Consequently, for every fixed $c\in\mathbb R^Q$ with $c^\top V_{\widetilde\xi}^{-1}(V_\Gamma+V_u)V_{\widetilde\xi}^{-1}c>0$,
\[\frac{\sqrt N\, c^\top(\widehat\beta-\beta)}{(c^\top\widehat Vc)^{1/2}}\xrightarrow{d}N(0,1),\]
where $\widehat V$ is the cluster-robust variance estimator with the unit as the cluster.
\end{proposition}
Because the score is summed over time before the outer product is formed, $\widehat\Omega$ accounts for both sources of temporal dependence within each unit: the heteroskedasticity and serial correlation of $u_{it}$, and the idiosyncratic loading $\gamma_i$, which enters every period through $\gamma_i^\top f_t$. 

With fixed $T$ and independent units, this estimator is consistent without the need to choose kernels or bandwidths. In the spherical case of Remark~\ref{rem:esf}, $\widehat{V}$ and the model-based estimator $\widehat\sigma^2T^{-1}\widehat V_{\widetilde\xi}^{-1}$, with $\widehat{\sigma}^2=(NT)^{-1}\sum_{i=1}^N\sum_{t=1}^T\widehat{\upsilon}_{it}^2$, have the same probability limit, although they generally differ in finite samples. In small samples, a degrees-of-freedom correction accounting for the $L_N$ columns of $\Phi$ may be applied. Under the group dependence of Remark~\ref{rem:grupos}, the scores $\widehat \chi_i$ are first summed within each group before $\widehat{\Omega}$ is computed.

Proposition \ref{prop:var} holds for each fixed law. The next result shows that plug-in coverage is uniform over the scale of the unexplained loadings, which is the dimension along which the large-T theory changes its rate. Let $\gamma_i=a\eta_i$ with $a\in[0,\overline{a}]$, where the primitives $(x_{i1},\ldots,x_{iT},\eta_i,u_{i1},\ldots,u_{iT})$, the function $g(\cdot)$ and the factors are held fixed. Then $V_{\Gamma}=a^2V_{\eta}$, where $V_{\eta}$ is defined as $V_{\Gamma}$ with $\gamma_i$ replaced by $\eta_i$, and we write $V(a)=V_{\widetilde{\xi}}^{-1}(a^2V_{\eta}+V_u)V_{\widetilde{\xi}}^{-1}$, $\widehat{\beta}(a)$ and $\widehat{V}(a)$ for the corresponding estimators.

\begin{corollary}\label{cor1}
Suppose that Assumptions \ref{a:iid}--\ref{a:id} hold with $\gamma_i$ replaced by $\eta_i$, and that $J^2/N\to0$. If $c\in\mathbb{R}^Q$ satisfies $\inf_{a\in[0,\overline{a}]}c^{\top}V(a)c>0$, then
\begin{equation*}
\sup_{a\in[0,\overline{a}]}\sup_{z\in\mathbb{R}}\left|P_a\left(\frac{\sqrt{N}c^{\top}(\widehat{\beta}(a)-\beta)}{(c^{\top}\widehat{V}(a)c)^{1/2}}\leq z\right)-\Phi(z)\right|\to0,
\end{equation*}
where $\Phi(\cdot)$ is the standard normal distribution function and $P_a$ the probabilities under the law indexed by $a$. In particular, the plug-in interval has uniformly correct asymptotic coverage over $a\in[0,\overline{a}]$, including $a=0$.
\end{corollary}

The corollary does not require uniform conditions over arbitrary laws, because all primitives other than the loading scale are held fixed. It does not cover the bootstrap percentile-$t$ intervals, whose studentiser is recomputed in each replication.

Although plug-in inference is asymptotically valid, a bootstrap procedure may be useful to avoid estimating the variance explicitly or to construct percentile-$t$ intervals. Since $\widehat\beta$ is asymptotically linear in the scores $\chi_i$, which are independent across units, the natural resampling scheme is a multiplier bootstrap at the unit level. Each score is perturbed as a whole, so that the scheme retains the full pattern of temporal dependence within units without imposing any structure on it. The proposed procedure is as follows.
\begin{enumerate}
\item Compute $\widehat\beta$, $\widehat V_{\widetilde\xi}$ and the scores $\widehat \chi_i$ in \eqref{eq:Vhat}.
\item For $b=1,\dots,B$, draw independent multipliers $\omega_1^{(b)},\dots,\omega_N^{(b)}$, independent of the data, with mean zero and unit variance. The default choice is Mammen's two-point distribution, with the Rademacher distribution or the standard normal as alternatives.
\item Compute
\begin{equation}\label{eq:boot}
\sqrt N\big(\widehat\beta^{*(b)}-\widehat\beta\big)=\widehat V_{\widetilde\xi}^{-1}\,\frac1{\sqrt N}\sum_{i=1}^N\omega_i^{(b)}\widehat \chi_i .
\end{equation}
\item Approximate the distribution of $\sqrt N(\widehat\beta-\beta)$ by the empirical distribution of the $B$ replications.
\end{enumerate}

Expression \eqref{eq:boot} is exactly what is obtained by re-estimating $\beta$ with the artificial data $y_{it}^*=x_{it}^\top\widehat\beta+\widehat\mu_{it}+\omega_i\widehat\upsilon_{it}$, where $\widehat\mu_{it}$ is element $i$ of $P_\Phi(y_t-X_t\widehat\beta)$, since $M_\Phi P_\Phi=0$. Hence, the bootstrap requires no re-estimation, and each replication reduces to a single matrix-vector product. Moreover, since a common multiplier scales the $T$ residuals of unit $i$, the procedure can be interpreted as a wild cluster bootstrap in which each unit forms a cluster.

For the percentile-$t$ interval, the standard error is recomputed in each replication from the bootstrap scores of the artificial data,
\[
\widehat\chi_i^{*(b)}=\omega_i^{(b)}\widehat\chi_i-\widehat H_i\big(\widehat\beta^{*(b)}-\widehat\beta\big),\qquad \widehat H_i=\frac1T\sum_{t=1}^T\widehat\xi_{it}\widehat\xi_{it}^\top,
\]
which replace $\widehat\chi_i$ in $\widehat\Omega$. With $t_j^{*(b)}=(\widehat\beta_j^{*(b)}-\widehat\beta_j)/\widehat{se}_j^{*(b)}$ and $q_j^*(\cdot)$ its empirical quantiles, the equal-tailed interval is $[\widehat\beta_j-q_j^*(1-\alpha/2)\,\widehat{se}_j,\ \widehat\beta_j-q_j^*(\alpha/2)\,\widehat{se}_j]$.

\begin{proposition}\label{prop:boot} Let $P^*$ denote probability conditional on the data. Under Assumptions~\ref{a:iid}--\ref{a:id}, $J^2/N\to0$, $E(\omega_1^4)<\infty$, and $V_{\Gamma}+V_u$ positive definite,
\[
\sup_{x\in\mathbb R^Q}\Big|P^*\big(\sqrt N(\widehat\beta^*-\widehat\beta)\le x\big)-P\big(\sqrt N(\widehat\beta-\beta)\le x\big)\Big|\xrightarrow{p}0 .
\]
Consequently, the bootstrap variance and the percentile and percentile-$t$ intervals are asymptotically valid.
\end{proposition}

\begin{remark}[Pairs bootstrap]\label{rem4} 
A conceptually simpler alternative is to resample with replacement $N$ complete units $(X_{i\cdot},y_{i\cdot})$, rebuild the sieve basis with the resampled time averages and recompute $\widehat\beta$. Its validity follows from independence across units and from Theorem~\ref{th:clt} applied to the bootstrap sample. It requires, however, recomputing and inverting $\Phi^\top\Phi$ in each replication, whereas \eqref{eq:boot} reuses a single projection. We therefore recommend the multiplier bootstrap.\end{remark}

The asymptotic theory only requires $J$ to grow more slowly than $N$, yet fast enough for the approximation bias to be negligible, namely $\sqrt{N}J^{-\kappa}\to0$. Since this condition holds for the mean-squared error optimal rate $J\asymp N^{1/(\kappa+1)}$ whenever $\kappa>1$, no undersmoothing is needed and $J$ can be selected by cross-validation. In practice, we select $J$ by $K$-fold cross-validation over units. For each candidate value, $\beta$ and the period-specific coefficients of the regressions of $y_t-X_t\beta$ on $\Phi(\overline X)$ are estimated after removing a block of units, and the outcomes of the units left out are then predicted. The selected $J$ minimises the resulting prediction error, averaged over blocks and over several random partitions of the units. Removing entire units rather than individual observations preserves the temporal dependence within each unit and prevents a unit's own observations from being used to predict it. Specifically, for each candidate $J$, the knots, $\widehat{\beta}$ and the period-specific coefficients are computed from the training units only, and the loss is the sum over the held-out units and all periods of the squared prediction errors of $y_{it}$. The theory above is stated for a deterministic sequence $J$. A formal analysis of inference after a data-driven choice of $J$ is beyond the scope of this paper, and Appendix B therefore reports the estimates for a prespecified range of values of $J$. With cubic B-splines, $J$ equals the number of interior knots plus three, and the knots are placed at equally spaced quantiles of each component of $\overline x_i$.

\begin{remark}[Weighted estimator]\label{rem:weighted}When the unexplained loadings are large, the composite error is serially correlated within units, and the periods could be weighted by an estimate of its within-unit covariance, as in feasible GLS. Appendix~D shows that weights acting only on deviations from unit means leave the projection step unchanged, preserve the invariance to additive unit effects of Remark~\ref{rem:uses} and yield a $\sqrt N$-consistent and asymptotically normal estimator. Weighting, however, brings no gain in the spherical case of Remark~\ref{rem:esf}, in which the regressors explain the loadings fully and the errors are spherical, or more generally when the within-unit covariance is spherical in deviations from unit means, as when the unexplained loadings load only on a constant factor and the idiosyncratic errors are spherical. Its efficiency gain is guaranteed only when the conditional within-unit covariance does not depend on the regressor history, and the feasible weight must be estimated from first-step residuals, which adds sampling noise in finite samples that the asymptotic theory does not reflect. The unweighted estimator, by contrast, is a single least squares regression with the cluster-robust standard errors of Proposition~\ref{prop:var}. We therefore recommend using the unweighted estimator in practice, as we do in the simulations and the application.\end{remark}

\section{Monte Carlo study}\label{sec:mc}
This section studies the finite-sample properties of our estimation procedure. We examine both the estimation accuracy and the coverage properties of the proposed inference procedures.

\subsection{Simulation setup}\label{subsec:simulation_setup}

The data are generated from \eqref{eq:ife} with $Q=2$ regressors, $K=3$ factors and $\beta=(1,-1)^\top$. The regressors are
\[
x_{q,it}=\mu_{iq}+a_{iq}^\top f_t+\pi_{q,it},\qquad a_{iq}=\overline a_q+2\,(\mu_{iq}^2-1/3)\,\iota_3+\eta_{iq},\qquad q=1,2,
\]
with $\mu_{iq}\sim U[-1,1]$, $\pi_{q,it}\sim N(0,1)$, $\eta_{iqk}\sim U[-0.5,0.5]$, $\overline a_1=(1,0.5,0)^\top$, $\overline a_2=(0,0.5,1)^\top$ and $\iota_3$ a vector of ones. Since the exposure of the regressors to the factors depends nonlinearly on $\mu_{iq}$, $m_t(\overline x_i)$ is a nonlinear function that varies over time. The loadings are $\lambda_i=g(\overline x_i)+\gamma_i$ with $\gamma_i\sim N(0,\sigma^2_\gamma I_3)$ independent of the regressors. In the nonlinear design,
\[
g_1(x)=0.8\sin(2x_1)+x_2^2,\qquad g_2(x)=\cos(2x_1)-e^{-x_2^2},\qquad g_3(x)=x_1^2-0.5\tanh(3x_2),
\]
and in the linear design $g_1(x)=x_1+0.5x_2$, $g_2(x)=0.5x_1-x_2$ and $g_3(x)=-x_1+x_2$. Each $g_k(\overline x_i)$ is normalised to unit variance, with means $(1,0,0)$. The first factor is a linear trend and the other two are independent Gaussian AR(1) processes with coefficient $0.5$. Each factor is scaled such that $T^{-1}\sum_tf_{kt}^2=1$, so that the variance of $\gamma_i^\top f_t$ averaged over the sample period equals $3\sigma^2_\gamma$. The factors are drawn once and kept fixed across replications.

We consider three scenarios: (S1) nonlinear $g$ and $\sigma^2_\gamma=0$, so that the loadings are fully explained by $\overline x_i$; (S2) nonlinear $g$ and $\sigma^2_\gamma\in\{0.1,0.25\}$; and (S3) linear $g$ and $\sigma^2_\gamma=0.1$, in which the linear Mundlak device is correctly specified. The idiosyncratic errors are (E1) i.i.d.\ $N(0,1)$ or (E2) AR(1) with coefficient 0.5 and a standard deviation that depends on $\overline x_{i,1}$ and increases over time, so that they are heteroskedastic, serially correlated and non-stationary. For the coverage study we add (E3) i.i.d.\ skewed errors $u_{it}=(\chi^2_{2,it}-2)/2$. We take $T\in\{5,10\}$ and $N\in\{50,100,200,500,1000\}$, and each design is replicated 1000 times.

The proposed estimator, which we refer to as the nonparametric Mundlak (NPM) estimator, uses additive cubic B-splines, with $J\in\{3,\dots,10\}$ selected by 5-fold cross-validation over units. It is compared with three alternatives: the infeasible oracle estimator \eqref{eq:ols_g}, which projects out the true $G(\overline X)$; the linear Mundlak estimator, which uses the basis $[1,\overline x_i^\top]$; and the pooled CCE estimator (CCEP) of \citet{pesaran2006}, which is consistent for fixed $T$ under the rank condition \citep{westerlund2019}. Confidence intervals are based on the plug-in variance estimator \eqref{eq:Vhat} with normal critical values and on the symmetric percentile-$t$ interval of the wild bootstrap of Section~\ref{sec:estimacion}, with Mammen multipliers and $B=999$.

\subsection{Simulation results}\label{subsec:simulation_results}

Table~\ref{tab:sim_rmse_E1_b1} reports the RMSE of the estimators of $\beta_1$ under i.i.d.\ errors; the results under heteroskedastic and serially correlated errors are given in Table~\ref{tab:sim_rmse_E2_b1} in Appendix~C and are qualitatively the same, as are the results for $\beta_2$ (not reported). In all designs, the RMSE of the NPM estimator decreases at the $\sqrt N$ rate, which indicates that its finite-sample bias is negligible relative to its sampling variability. When the loadings depend nonlinearly on $\overline x_i$, the RMSE of the linear Mundlak estimator decreases more slowly and levels off for $T=10$, which indicates a non-vanishing bias as $N$ grows. In the linear design both estimators perform almost identically, so that the flexibility of the nonparametric approach comes at little cost. The infeasible oracle is more precise when the errors are i.i.d.\ and the loadings are fully explained by $\overline x_i$. Because it also exploits variation of the regressors between units, its advantage shrinks when the composite error is persistent within units. It narrows as the variance of the idiosyncratic loadings grows and essentially disappears under serially correlated errors, where the NPM estimator performs as well as or better than the oracle except in the smallest samples.

The comparison with the CCEP depends on how well the loadings are explained by $\overline x_i$. When $\overline x_i$ explains all or most of the variation in the loadings, the NPM estimator is clearly more precise. This is in particular true for $T=5$, where the cross-sectional averages absorb a large part of the time variation of the data. As the variance of the idiosyncratic loadings grows and $T$ increases, the CCEP becomes competitive and is slightly more precise for $\sigma^2_\gamma=0.25$ and $T=10$. Overall, the NPM estimator performs best in very short panels in which the loadings are well explained by the regressors.

\begin{table}[htbp]\centering\footnotesize
\caption{RMSE of the estimators of $\beta_1$, errors i.i.d.\ $N(0,1)$}
\label{tab:sim_rmse_E1_b1}
\setlength{\tabcolsep}{4pt}
\begin{tabular}{llcccccccc}
\toprule
 & & \multicolumn{4}{c}{$T=5$} & \multicolumn{4}{c}{$T=10$} \\
\cmidrule(lr){3-6}\cmidrule(lr){7-10}
 & $N$ & NPM & Oracle & Lin.\ Mundlak & CCEP & NPM & Oracle & Lin.\ Mundlak & CCEP \\
\midrule
S1, $\sigma^2_\gamma=0$ & 50 & 0.075 & 0.051 & 0.092 & 0.125 & 0.057 & 0.035 & 0.085 & 0.064 \\
 & 100 & 0.051 & 0.037 & 0.067 & 0.081 & 0.035 & 0.023 & 0.067 & 0.040 \\
 & 200 & 0.035 & 0.026 & 0.050 & 0.052 & 0.023 & 0.016 & 0.054 & 0.027 \\
 & 500 & 0.021 & 0.016 & 0.034 & 0.033 & 0.014 & 0.010 & 0.047 & 0.017 \\
 & 1000 & 0.015 & 0.012 & 0.028 & 0.023 & 0.010 & 0.008 & 0.045 & 0.012 \\
\addlinespace
S2, $\sigma^2_\gamma=0.1$ & 50 & 0.080 & 0.063 & 0.092 & 0.124 & 0.062 & 0.043 & 0.088 & 0.062 \\
 & 100 & 0.052 & 0.044 & 0.068 & 0.080 & 0.039 & 0.030 & 0.070 & 0.041 \\
 & 200 & 0.036 & 0.031 & 0.050 & 0.056 & 0.027 & 0.022 & 0.056 & 0.028 \\
 & 500 & 0.022 & 0.019 & 0.035 & 0.033 & 0.016 & 0.013 & 0.049 & 0.017 \\
 & 1000 & 0.015 & 0.014 & 0.027 & 0.023 & 0.011 & 0.010 & 0.044 & 0.012 \\
\addlinespace
S2, $\sigma^2_\gamma=0.25$ & 50 & 0.085 & 0.077 & 0.098 & 0.129 & 0.070 & 0.054 & 0.090 & 0.062 \\
 & 100 & 0.057 & 0.052 & 0.070 & 0.080 & 0.044 & 0.040 & 0.072 & 0.042 \\
 & 200 & 0.040 & 0.037 & 0.053 & 0.054 & 0.030 & 0.027 & 0.057 & 0.027 \\
 & 500 & 0.024 & 0.024 & 0.036 & 0.033 & 0.019 & 0.017 & 0.048 & 0.018 \\
 & 1000 & 0.017 & 0.017 & 0.029 & 0.023 & 0.013 & 0.012 & 0.045 & 0.012 \\
\addlinespace
S3, $\sigma^2_\gamma=0.1$ & 50 & 0.078 & 0.074 & 0.074 & 0.147 & 0.052 & 0.049 & 0.049 & 0.065 \\
 & 100 & 0.050 & 0.048 & 0.048 & 0.087 & 0.036 & 0.035 & 0.035 & 0.044 \\
 & 200 & 0.036 & 0.036 & 0.036 & 0.056 & 0.025 & 0.025 & 0.025 & 0.029 \\
 & 500 & 0.022 & 0.022 & 0.022 & 0.034 & 0.016 & 0.016 & 0.016 & 0.017 \\
 & 1000 & 0.016 & 0.016 & 0.016 & 0.024 & 0.011 & 0.011 & 0.011 & 0.012 \\
\bottomrule
\end{tabular}
\begin{minipage}{0.95\linewidth}\footnotesize\smallskip
\textit{Notes:} S1, S2: nonlinear $g$; S3: linear $g$. NPM: $J$ by 5-fold cross-validation. Oracle: projection on the true $G(\overline X)$. Lin.\ Mundlak: basis $[1,\overline x_i^\top]$. CCEP: pooled CCE. 1000 replications.
\end{minipage}
\end{table}

Table~\ref{tab:sim_cov95_b1_T5} reports the empirical coverage of nominal 95\% intervals for $\beta_1$ with $T=5$. We provide the results for $T=10$ in Table~\ref{tab:sim_cov95_b1_T10} in Appendix~C.
Both the plug-in and the percentile-$t$ intervals have close to nominal coverage for moderate sample sizes in all designs, including heteroskedastic, serially correlated and skewed errors, which confirms that clustering at the unit level accounts for the dependence within units. In line with the continuity of the limiting distribution, coverage does not depend on the variance of the idiosyncratic loadings. In the settings with the smallest sample sizes both intervals undercover slightly. The percentile-$t$ interval reduces this distortion to a certain extent, but the two procedures become indistinguishable as $N$ grows.

\begin{table}[htbp]\centering\footnotesize
\caption{Empirical coverage of nominal 95\% intervals for $\beta_1$, $T=5$}
\label{tab:sim_cov95_b1_T5}
\setlength{\tabcolsep}{4pt}
\begin{tabular}{llccccccccc}
\toprule
 & & \multicolumn{3}{c}{E1} & \multicolumn{3}{c}{E2} & \multicolumn{3}{c}{E3} \\
\cmidrule(lr){3-5}\cmidrule(lr){6-8}\cmidrule(lr){9-11}
$\sigma^2_\gamma$ & $N$ & Plug-in & Perc.-$t$ & Length & Plug-in & Perc.-$t$ & Length & Plug-in & Perc.-$t$ & Length \\
\midrule
0 & 50 & 0.927 & 0.932 & 1.03 & 0.911 & 0.915 & 1.02 & 0.914 & 0.923 & 1.03 \\
 & 100 & 0.918 & 0.925 & 1.02 & 0.935 & 0.936 & 1.01 & 0.927 & 0.935 & 1.01 \\
 & 200 & 0.939 & 0.942 & 1.01 & 0.933 & 0.932 & 1.00 & 0.937 & 0.937 & 1.00 \\
 & 500 & 0.952 & 0.953 & 1.00 & 0.934 & 0.936 & 1.00 & 0.960 & 0.959 & 1.00 \\
 & 1000 & 0.944 & 0.943 & 1.00 & 0.956 & 0.954 & 1.00 & 0.932 & 0.930 & 1.00 \\
\addlinespace
0.1 & 50 & 0.907 & 0.917 & 1.03 & 0.901 & 0.909 & 1.02 & 0.910 & 0.913 & 1.03 \\
 & 100 & 0.933 & 0.936 & 1.02 & 0.911 & 0.918 & 1.01 & 0.942 & 0.943 & 1.01 \\
 & 200 & 0.949 & 0.948 & 1.01 & 0.951 & 0.956 & 1.01 & 0.928 & 0.933 & 1.01 \\
 & 500 & 0.943 & 0.942 & 1.00 & 0.946 & 0.945 & 1.00 & 0.941 & 0.942 & 1.00 \\
 & 1000 & 0.957 & 0.956 & 1.00 & 0.949 & 0.945 & 1.00 & 0.943 & 0.944 & 1.00 \\
\addlinespace
0.25 & 50 & 0.914 & 0.920 & 1.03 & 0.886 & 0.894 & 1.02 & 0.910 & 0.916 & 1.02 \\
 & 100 & 0.933 & 0.942 & 1.02 & 0.916 & 0.917 & 1.01 & 0.926 & 0.933 & 1.01 \\
 & 200 & 0.930 & 0.935 & 1.01 & 0.940 & 0.942 & 1.01 & 0.926 & 0.931 & 1.01 \\
 & 500 & 0.945 & 0.947 & 1.00 & 0.942 & 0.940 & 1.00 & 0.964 & 0.967 & 1.00 \\
 & 1000 & 0.945 & 0.944 & 1.00 & 0.948 & 0.949 & 1.00 & 0.958 & 0.954 & 1.00 \\
\bottomrule
\end{tabular}
\begin{minipage}{0.92\linewidth}\footnotesize\smallskip
\textit{Notes:} Plug-in: unit-clustered variance estimator \eqref{eq:Vhat} with normal critical values. Perc.-$t$: symmetric wild bootstrap percentile-$t$ interval (Mammen multipliers, $B=999$). Length: average length of the percentile-$t$ interval relative to the plug-in interval. Nonlinear $g$, 1000 replications.
\end{minipage}
\end{table}

\section{Environmental taxes and labour productivity in EU manufacturing}\label{sec:aplicacion}

Environmental taxes are one of the main instruments through which the European Union pursues the decarbonisation of its economy. Since most of them are levied on energy products, they weigh most heavily on energy-intensive industries, and their consequences for competitiveness remain a central concern for policymakers. This section applies the proposed method to assess whether these taxes affect the productivity of European manufacturing. Two opposing views dominate the debate. The traditional view holds that such taxes increase production costs and therefore depress productivity, whereas the Porter hypothesis maintains that well-designed regulation may induce innovations whose benefits more than offset those costs \citep{porter1991,porter1995}. Following \citet{jaffe1997}, the literature distinguishes a weak version of the hypothesis, under which regulation stimulates innovation, a strong version, under which it raises productivity, and a narrow version, under which market-based instruments such as taxes are particularly effective in producing these outcomes. The empirical evidence on the strong version remains inconclusive \citep{ambec2013,dechezlepretre2017}, and European manufacturing is no exception. \citet{franco2017} and \citet{albrizio2017} report positive effects of environmental policy on productivity, whereas \citet{rubashkina2015} find no such effect.

Part of this lack of consensus may stem from the treatment of unobserved heterogeneity. Industries differ markedly in their exposure to common shocks, such as the 2008--2009 recession, the sovereign debt crisis, swings in energy prices or the COVID-19 pandemic, and those most exposed to energy shocks are also the most heavily taxed. Existing studies control for heterogeneity through additive fixed effects, which impose the same response to common shocks on all industries and therefore cannot account for this pattern. Interactive fixed effects models are designed precisely for this situation, but the usual estimators require long time series, which are not available for industry-level tax data. To the best of our knowledge, this application provides the first evaluation of the Porter hypothesis based on a factor model with interactive fixed effects. It allows the exposure of each industry to common shocks to be correlated with its environmental tax burden, remains valid with few periods and thereby offers new evidence on the strong version of the hypothesis.

\subsection{Economic model}\label{sec:econ}

Consider a panel of manufacturing industries observed in several countries, where each country-industry pair constitutes a cross-sectional unit $i$. Output is generated by the Cobb-Douglas production function $Y_{it}=A_{it}K_{it}^{\alpha}L_{it}^{1-\alpha}$, where $K$ denotes the capital stock, $L$ hours worked, and $A_{it}$ total factor productivity. Following \citet{lanoie2008} and \citet{rubashkina2015}, environmental taxes enter the model through total factor productivity, on which they act through two opposing channels, namely higher production costs and induced innovation. Total factor productivity further depends on the knowledge capital of the industry, measured by its R\&D intensity and the share of intangible assets, and on common shocks to which each industry responds with its own intensity,
\[
\ln A_{it}=\beta_1 ET_{it}+\delta^\top W_{it}+\lambda_i^\top f_t+u_{it}.
\]
Dividing the production function by hours and taking logarithms yields the following labour productivity equation
\begin{equation}\label{eq:economico}
y_{it}=\beta_1 ET_{it}+\beta_2 k_{it}+\delta^\top W_{it}+\lambda_i^\top f_t+u_{it},
\end{equation}
where $y_{it}$ is the logarithm of real gross value added per hour worked, $k_{it}$ is the logarithm of fixed capital per hour, $W_{it}$ contains R\&D intensity and the share of intangible capital, and $ET_{it}$ is the environmental tax intensity, defined as environmental taxes paid as a percentage of the average gross value added at current prices in 2008--2010. 

The coefficient $\beta_2$ equals the output elasticity of capital, while $\beta_1$ measures the semi-elasticity of labour productivity with respect to the environmental tax intensity, measured in percentage points of base-period value added. Under the maintained assumptions, a negative $\beta_1$ would be in line with the traditional view and a positive one with the strong version of the Porter hypothesis. A coefficient close to zero and precisely estimated would indicate that taxes have no sizeable net association with productivity, but it would not reveal whether this reflects offsetting cost and innovation channels or the absence of both. By contrast, the narrow version concerns the effect of regulation on innovation rather than on productivity and therefore lies outside the scope of (\ref{eq:economico}).

Model \eqref{eq:economico} is a particular case of the interactive fixed effects model \eqref{eq:ife}, in which the factors $f_t$ represent the common shocks and the loadings $\lambda_i$ measure the intensity with which each industry responds to them. Following Section \ref{sec:modelo}, we model these loadings through the nonparametric Mundlak device \eqref{eq:mundlak}, so that the exposure of each industry to common shocks may depend, in an unrestricted way, on its average tax burden and capital intensity over the sample period. The remaining part of the exposure, $\gamma_i$, is only required to be mean-independent of the whole path of the regressors, which allows industries with similar average characteristics to respond differently to common shocks as long as these differences are unrelated to the evolution of their taxes and capital.

The second identifying restriction is strict exogeneity, Assumption \ref{a:exo}. Measuring tax payments relative to base-period value added removes the mechanical contemporaneous link between the denominator of $ET_{it}$ and labour productivity. Tax payments, however, still depend on production, fuel use and exemptions, so that a productivity shock may affect current or future tax payments, and averaging over sub-periods attenuates but does not remove this feedback. Since no plausibly exogenous policy change is available for all countries and industries, we interpret $\beta_1$ as the conditional association between tax intensity and labour productivity, net of the heterogeneous exposure to common shocks captured by the loadings, rather than as a causal effect.

We estimate five specifications of model \eqref{eq:economico}. The baseline specification, Model (1), includes environmental tax intensity and capital per hour as regressors, $x_{it}=(ET_{it},k_{it})^{\top}$. Model (2) adds R\&D intensity and the share of intangible assets to control for the knowledge capital of the industry. Since R\&D may itself respond to environmental taxes, Model (2) conditions on a possible mediator, and its tax coefficient should be read as an association holding knowledge capital fixed. It is also estimated on a smaller sample of 11 countries. The remaining specifications assess the robustness of the results to the measurement of the main variables. Model (3) replaces total environmental taxes with energy taxes, $ET_{it}^{energy}$, which account for most of the environmental taxes paid by manufacturing, while Models (4) and (5) construct the capital stock with depreciation rates of $6\%$ and $10\%$, respectively, instead of the $8\%$ used in the baseline.

\subsection{Data}\label{sec:datos}

The data cover 12 manufacturing industries in 18 EU countries over 2008--2021. Value added, hours worked, investment, R\&D and intangible capital are taken from the EUKLEMS \& INTANProd database \citep{bontadini2023}, and the environmental and energy taxes paid by each industry from the environmental tax accounts of Eurostat. Annual observations are averaged over five sub-periods (2008--2010, 2011--2013, 2014--2016, 2017--2019 and 2020--2021), so that $T=5$, and the resulting balanced panel contains $N=210$ country--industry units. Model~(2) is restricted to $N=115$ units in 11 countries, because the share of intangible capital is not available for the remaining ones. Appendix~B describes the sample and the construction of the variables in detail. Table~\ref{tab:desc} reports summary statistics.

\begin{table}[ht]\centering\small
\caption{Summary statistics}\label{tab:desc}
\begin{tabular}{lrrrrrr}
\toprule
Variable & Obs. & Mean & Std.\ dev. & Min. & Median & Max.\\
\midrule
$y$ (log labour productivity) & 1050 & 3.469 & 0.795 & 1.098 & 3.601 & 5.812\\
$ET$ & 1050 & 1.785 & 3.054 & 0.054 & 1.057 & 36.928\\
$ET^{\text{energy}}$ & 1050 & 1.546 & 2.954 & 0.017 & 0.848 & 35.440\\
$k$ ($\delta=0.08$) & 1050 & 4.248 & 1.021 & 0.902 & 4.316 & 6.877\\
$k$ ($\delta=0.06$) & 1050 & 4.468 & 1.046 & 1.016 & 4.553 & 7.148\\
$k$ ($\delta=0.10$) & 1050 & 4.065 & 1.007 & 0.802 & 4.115 & 6.676\\
R\&D intensity & 978 & 5.087 & 7.163 & $-1.274$ & 2.212 & 58.563\\
Intangible share & 635 & 0.328 & 0.202 & 0.032 & 0.282 & 0.907\\
\bottomrule
\end{tabular}

\smallskip
\begin{minipage}{0.92\textwidth}\footnotesize
Notes: Sub-period averages for the 210 country--industry units, $T=5$. $y$: log real value added per hour worked (2015 euros); $ET$ and $ET^{\text{energy}}$: environmental and energy tax payments as a percentage of value added in 2008--2010; $k$: log fixed capital per hour worked (perpetual inventory with depreciation rate $\delta$); R\&D intensity as a percentage of value added; intangible share of the capital stock.
\end{minipage}
\end{table}

Labour productivity and capital per hour vary mostly across units, which underlines the importance of controlling for unobserved heterogeneity. Environmental taxes amount to about 1\,\% of value added for the median unit, but their distribution has a long right tail. The highest values correspond to the chemical industry (C20) of Slovakia, Romania, Hungary and Czechia, where tax payments exceed 10\,\% of value added. Energy taxes account for most environmental taxes paid by manufacturing, so that $ET$ and $ET^{\text{energy}}$ follow very similar patterns.

\subsection{Empirical results}\label{sec:resultados}

The sieve $\Phi(\overline{X})$ is built from additive cubic B-splines in each component of the time averages, and the number of basis functions $J$ is selected by 5-fold cross-validation over units, averaged over 20 random splits. Inference is based on the plug-in variance estimator \eqref{eq:Vhat} with unit clusters and on the wild multiplier bootstrap, with Mammen multipliers and $B=10{,}000$ replications. Table~\ref{tab:res} reports the estimates together with the plug-in standard errors and the 95\,\% percentile-$t$ bootstrap intervals with unit and country clusters.

\begin{table}[ht]\centering\small
\caption{Environmental taxes and labour productivity}\label{tab:res}
\footnotesize\setlength{\tabcolsep}{2.4pt}
\begin{tabular}{lccccc}
\toprule
& (1) & (2) & (3) & (4) & (5)\\
\midrule
$ET$ & 0.0090 & 0.0193 & & 0.0088 & 0.0092\\
& (0.0061) & (0.0112) & & (0.0060) & (0.0062)\\
& $[-0.014, 0.022]$ & $[-0.002, 0.044]$ & & $[-0.013, 0.021]$ & $[-0.014, 0.022]$\\
& $\{-0.025, 0.023\}$ & $\{-0.009, 0.059\}$ & & $\{-0.025, 0.022\}$ & $\{-0.028, 0.023\}$\\[3pt]
$ET^{\text{energy}}$ & & & 0.0106 & & \\
& & & (0.0061) & & \\
& & & $[-0.011, 0.024]$ & & \\
& & & $\{-0.020, 0.023\}$ & & \\[3pt]
$k$ & 0.2543$^{*}$ & 0.1589 & 0.2555$^{*}$ & 0.2794$^{**}$ & 0.2279$^{*}$\\
& (0.0994) & (0.1339) & (0.1028) & (0.1011) & (0.0960)\\
& $[0.064, 0.464]$ & $[-0.076, 0.437]$ & $[0.061, 0.470]$ & $[0.090, 0.500]$ & $[0.042, 0.422]$\\
& $\{0.117, 0.410\}$ & $\{-0.053, 0.421\}$ & $\{0.121, 0.413\}$ & $\{0.145, 0.432\}$ & $\{0.095, 0.381\}$\\[3pt]
R\&D intensity & & $-0.0209^{***}$ & & & \\
& & (0.0060) & & & \\
& & $[-0.035, -0.010]$ & & & \\
& & $\{-0.037, -0.006\}$ & & & \\[3pt]
Intangible share & & $-0.0061$ & & & \\
& & (0.4047) & & & \\
& & $[-0.874, 0.768]$ & & & \\
& & $\{-0.745, 0.713\}$ & & & \\
\midrule
Depreciation rate $\delta$ & 0.08 & 0.08 & 0.08 & 0.06 & 0.10\\
$N$ & 210 & 115 & 210 & 210 & 210\\
$J$ (cross-validation) & 3 & 3 & 4 & 3 & 3\\
\bottomrule
\end{tabular}

\smallskip
\begin{minipage}{0.95\textwidth}\footnotesize
Notes: Dependent variable: log labour productivity; $T=5$. Parentheses: plug-in standard errors with unit clusters. Brackets: 95\,\% wild bootstrap percentile-$t$ intervals with unit clusters. Braces: 95\,\% wild bootstrap percentile-$t$ intervals with country clusters (18 countries; 11 in Model~(2)). Mammen multipliers, $B=10{,}000$. $^{*}$, $^{**}$, $^{***}$: significance at the 5\,\%, 1\,\% and 0.1\,\% levels (plug-in).
\end{minipage}
\end{table}

The capital elasticity lies between 0.23 and 0.28 and is significant at the 5\,\% level in Models~(1) and (3)--(5), regardless of the inference procedure. As expected, it decreases with the depreciation rate, from 0.28 with $\delta=0.06$ to 0.23 with $\delta=0.10$. In Model~(2) it falls to 0.16 and is no longer significant. This reduction is mainly a sample effect, since the baseline specification estimated on the 115 units of Model~(2) yields 0.19, with a standard error of 0.16.

The coefficient on environmental tax intensity is small and positive. In Models~(1), (4) and (5) it is about 0.009, which implies that an increase in environmental taxes of one percentage point of value added is associated with a rise in labour productivity of roughly 0.9\,\%. The estimate for energy taxes is very similar, 0.011. None of these coefficients is significant at the 5\,\% level under any inference procedure. The largest estimate, 0.019 in Model~(2), has a plug-in $p$-value of 0.08 and a percentile-$t$ $p$-value of 0.09. The intervals are, however, wide relative to these magnitudes. In Model (1), the country-clustered interval $[-0.025,0.023]$ is compatible with a productivity decline of about $2.5\%$ or an increase of about $2.3\%$ for a one-percentage-point rise in tax intensity.

These results do not allow us to discriminate between the competing views. All intervals include both negative and positive associations of economically relevant size, so the data do not determine the sign of the conditional association between tax intensity and productivity. In particular, the absence of a significant negative coefficient does not establish that environmental taxes are harmless for productivity, and the absence of a significant positive coefficient provides no evidence for the strong version of the Porter hypothesis. A claim that the effect is economically negligible would require a justified equivalence margin and more precise estimates. These conclusions are in line with \citet{rubashkina2015}, who do not detect a productivity effect, and qualify the positive effects reported by \citet{franco2017} and \citet{albrizio2017}. Among the controls, R\&D intensity has a negative and significant coefficient, $-0.021$, under all procedures, whereas the share of intangible capital is far from significant. The coefficient on R\&D intensity reflects the conditional association between the two variables and should not be interpreted as an effect of environmental taxes on innovation, which would be the object of the weak version of the hypothesis.

Table~\ref{tab:inf} compares the 95\,\% confidence intervals obtained with five procedures, namely the plug-in interval, the percentile and percentile-$t$ intervals of the wild bootstrap (the latter recomputing the standard error in each replication), the cross-sectional bootstrap of \citet{keilbar2025} and the percentile-$t$ interval with country clusters. All bootstrap procedures keep the estimated projection fixed. In particular, the cross-sectional bootstrap resamples units with replacement from the projected data computed once on the original sample, so that, unlike the pairs bootstrap of Remark \ref{rem4}, it does not rebuild the sieve basis.

\begin{table}[ht]\centering\scriptsize
\caption{95\,\% confidence intervals under alternative inference procedures}\label{tab:inf}
\setlength{\tabcolsep}{1.8pt}
\begin{tabular}{llrccccc}
\toprule
& & & & & Percentile-$t$ & XS & Percentile-$t$\\
Model & Variable & Est. & Plug-in & Percentile & (units) & bootstrap & (countries)\\
\midrule
(1) & $ET$ & 0.0090 & $[-0.003, 0.021]$ & $[-0.003, 0.022]$ & $[-0.014, 0.022]$ & $[-0.009, 0.027]$ & $[-0.025, 0.023]$\\
(1) & $k$ ($\delta=0.08$) & 0.2543 & $[0.059, 0.449]$ & $[0.063, 0.451]$ & $[0.064, 0.464]$ & $[0.061, 0.447]$ & $[0.117, 0.410]$\\[2pt]
(2) & $ET$ & 0.0193 & $[-0.003, 0.041]$ & $[-0.002, 0.042]$ & $[-0.002, 0.044]$ & $[-0.002, 0.041]$ & $[-0.009, 0.059]$\\
(2) & $k$ ($\delta=0.08$) & 0.1589 & $[-0.104, 0.421]$ & $[-0.076, 0.433]$ & $[-0.076, 0.437]$ & $[-0.103, 0.421]$ & $[-0.053, 0.421]$\\
(2) & R\&D intensity & $-0.0209$ & $[-0.033, -0.009]$ & $[-0.033, -0.010]$ & $[-0.035, -0.010]$ & $[-0.033, -0.009]$ & $[-0.037, -0.006]$\\
(2) & Intangible sh. & $-0.0061$ & $[-0.799, 0.787]$ & $[-0.819, 0.751]$ & $[-0.874, 0.768]$ & $[-0.811, 0.798]$ & $[-0.745, 0.713]$\\[2pt]
(3) & $ET^{\text{energy}}$ & 0.0106 & $[-0.001, 0.022]$ & $[-0.001, 0.023]$ & $[-0.011, 0.024]$ & $[-0.011, 0.032]$ & $[-0.020, 0.023]$\\
(3) & $k$ ($\delta=0.08$) & 0.2555 & $[0.054, 0.457]$ & $[0.059, 0.460]$ & $[0.061, 0.470]$ & $[0.052, 0.459]$ & $[0.121, 0.413]$\\[2pt]
(4) & $ET$ & 0.0088 & $[-0.003, 0.021]$ & $[-0.003, 0.021]$ & $[-0.013, 0.021]$ & $[-0.008, 0.026]$ & $[-0.025, 0.022]$\\
(4) & $k$ ($\delta=0.06$) & 0.2794 & $[0.081, 0.478]$ & $[0.081, 0.484]$ & $[0.090, 0.500]$ & $[0.083, 0.475]$ & $[0.145, 0.432]$\\[2pt]
(5) & $ET$ & 0.0092 & $[-0.003, 0.021]$ & $[-0.003, 0.022]$ & $[-0.014, 0.022]$ & $[-0.009, 0.028]$ & $[-0.028, 0.023]$\\
(5) & $k$ ($\delta=0.10$) & 0.2279 & $[0.040, 0.416]$ & $[0.043, 0.419]$ & $[0.042, 0.422]$ & $[0.040, 0.416]$ & $[0.095, 0.381]$\\
\bottomrule
\end{tabular}

\smallskip
\begin{minipage}{0.97\textwidth}\footnotesize
Notes: Plug-in: unit-clustered variance estimator with normal critical values. Percentile: wild bootstrap, Efron percentile interval. Percentile-$t$: wild bootstrap, studentised with standard errors recomputed in each replication, equal-tailed. XS bootstrap: cross-sectional bootstrap of \citet{keilbar2025}, symmetric interval. Mammen multipliers, $B=10{,}000$.
\end{minipage}
\end{table}

At the 5\,\% level, all procedures lead to the same conclusion for every coefficient, and the differences concern only the shape and width of the intervals. The percentile intervals essentially coincide with the plug-in ones, as expected from the fact that the wild bootstrap reproduces the plug-in variance. For $ET$, the percentile-$t$ intervals are clearly asymmetric. In Model~(1), for instance, the interval is $[-0.014, 0.022]$, compared with the plug-in interval $[-0.003, 0.021]$, so that the lower bound lies about four times further from zero. The studentised bootstrap thus captures a left-skewed sampling distribution, which is consistent with the influence of the small number of chemical units with very high tax intensities. The cross-sectional bootstrap of \citet{keilbar2025} also widens the intervals for $ET$ but, being symmetric by construction, cannot reveal that the additional uncertainty lies on the left. Clustering by country widens the intervals for $ET$ further, whereas for capital it produces narrower intervals than unit clustering, which is consistent with, but does not establish, a negative correlation of the unit contributions for $k$ within countries. With only 18 countries, or 11 in Model (2), and under the group-level conditions of Remark \ref{rem:grupos}, the country-clustered intervals should be read as a sensitivity check. For capital and R\&D, all procedures give very similar intervals.

We next examine the sensitivity of the results to the number of basis functions. Cross-validation selects the smallest sieve in the grid, $J=3$, in all specifications except Model (3), where it selects $J=4$. Table~\ref{tab:J} in Appendix B shows that the estimates are robust to this choice. The capital elasticity increases gradually with $J$, from 0.25 to about 0.30 in Model (1) for values of $J$ between 8 and 15, a change of roughly half a standard error. The coefficient on environmental tax intensity, $ET$, is even more stable, remaining between 0.007 and 0.011 for all values of $J$ in Models (1) and (3)--(5). Only in Model (2), which is estimated on a smaller sample, does it vary more noticeably. 

Finally, we examine the influence of the chemical industry, which concentrates the highest tax intensities in the sample. When the 16 units of the chemical industry (C20) are excluded, the coefficient on environmental tax intensity $ET$ changes sign and becomes about $-0.010$ in Models (1), (4) and (5) and $-0.013$ for energy taxes. Its standard error roughly doubles, from $0.0061$ to $0.0124$ in Model (1), so that the coefficient remains far from significant. By contrast, the capital elasticity is essentially unaffected, with a value of $0.277$ in Model (1). In Model (2), the estimate is similar with and without the chemical industry, $0.019$ and $0.021$, respectively. The small positive point estimate obtained in the full sample therefore rests on a few chemical units with very high tax intensities. Removing a single industry changes both the sign and the precision of the estimated association, which reinforces the conclusion that the data do not determine its sign.

\section{Conclusions}\label{sec:conclusiones}

This paper has proposed an estimator for interactive fixed effects panel models with a fixed number of periods, in which the factor loadings are allowed to be correlated with the regressors. Modelling the loadings as an unknown smooth function of the time-averaged regressors turns the interactive effects model into a partially linear panel, which is estimated in a single step by sieve projection without estimating the factors or the loadings. With $T$ fixed, the estimator is $\sqrt{N}$-consistent and asymptotically normal for each data-generating process, its variance can be estimated by a cluster-robust plug-in estimator, and a multiplier bootstrap at the unit level is valid. These properties hold under arbitrary heteroskedasticity and serial correlation within units, the same procedure applies whether or not the regressors explain the loadings fully, and plug-in coverage is uniform over the scale of the unexplained loadings. A feasible GLS version of the estimator in Appendix~D accounts for the serial correlation induced by the unexplained loadings and is asymptotically normal under the same conditions, but we recommend the unweighted estimator for its simplicity and its efficiency in the spherical case. None of these procedures requires the number of factors to be specified or estimated, and the number of factors may exceed the number of periods. Estimators that impose the reduced rank of the period-specific projections might be more precise when the number of factors is small relative to $T$, at the cost of having to determine it. The simulations corroborate the good performance of the estimator in finite samples. The identifying restriction is that, given the time averages, the remaining exposure of each unit is unrelated to the path of its regressors, and its failure, for instance when exposure depends on the direction of change of the regressors, biases the estimator. Finally, the empirical application revisits the Porter hypothesis for European manufacturing in a setting in which industries respond heterogeneously to common shocks and their responses may be correlated with their environmental tax burden. Once this heterogeneity is taken into account, the estimated association between environmental taxes and labour productivity is small and not significant, but the intervals are compatible with moderate effects of either sign and the point estimate changes sign when the chemical industry is excluded. The data therefore support neither the traditional view nor the strong version of the Porter hypothesis, and establishing that environmental taxes are neutral for productivity would require more precise evidence, ideally based on policy changes that are plausibly exogenous.


\appendix
\section*{Appendix A: Proofs}
\addcontentsline{toc}{section}{Appendix A: Proofs}
\renewcommand{\theequation}{A.\arabic{equation}}
\setcounter{equation}{0}

Throughout the appendix, $T$, $Q$ and $K$ are fixed, and $C$ denotes a generic positive constant whose value may change from one expression to another. We let $L_N=\operatorname{rank}\Phi(\overline X)=O(J)$, and denote by $\mathcal X=\{x_{i1},\dots,x_{iT}\}_{i\le N}$ the regressors of the whole sample. In matrix form, the decomposition of Section~\ref{sec:estimacion} reads $X_t=m_t(\overline X)+\widetilde\xi_t$, where $m_t(\overline X)$ and $\widetilde\xi_t$ are the $N\times Q$ matrices with rows $m_t(\overline x_i)^\top$ and $\widetilde\xi_{it}^\top$, and $\upsilon_t=\Gamma f_t+u_t$ is the composite error in \eqref{eq:plmG}. By Assumptions~\ref{a:iid}--\ref{a:mund}, the rows of $\widetilde\xi_t$ and $\upsilon_t$ are independent across units conditionally on $\overline X$ and on $\mathcal X$, respectively, and
\begin{equation}\label{eq:A:mom}
E(\widetilde\xi_{it}\mid\overline x_i)=0,\qquad E(\|\widetilde\xi_{it}\|^2\mid\overline x_i)\le C,\qquad E(\upsilon_{it}\mid\mathcal X)=0,\qquad E(\upsilon_{it}^2\mid\mathcal X)\le C .
\end{equation}

\begin{lemma}\label{lem:proj} Under Assumptions~\ref{a:iid}, \ref{a:mund} and \ref{a:sieve}, for each $t\le T$, as $N\to\infty$,
\begin{align}
&\text{(a)}\quad \tfrac1N\|M_\Phi G(\overline X)\|_F^2=O(J^{-\kappa}),\qquad \tfrac1N\|M_\Phi m_t(\overline X)\|_F^2=O(J^{-\kappa});\label{eq:la}\\
&\text{(b)}\quad \tfrac1N\|P_\Phi\widetilde\xi_t\|_F^2=O_p(J/N);\label{eq:lb}\\
&\text{(c)}\quad \tfrac1N\|P_\Phi \upsilon_t\|^2=O_p(J/N);\label{eq:lc}\\
&\text{(d)}\quad \tfrac1N\widetilde\xi_t^\top P_\Phi \upsilon_t=O_p\big(J^{1/2}/N\big),\qquad \tfrac1N m_t(\overline X)^\top M_\Phi \upsilon_t=O_p\big(N^{-1/2}J^{-\kappa/2}\big).\label{eq:ld}
\end{align}
\end{lemma}
\textbf{Proof}:
\emph{(a)} The first bound measures how much of the loadings is not captured by the sieve space. Since $P_\Phi$ is the orthogonal projector onto the column space of $\Phi(\overline X)$, $P_\Phi G(\overline X)$ is the best approximation of $G(\overline X)$ in that space, that is, $\|M_\Phi G(\overline X)\|_F\le\|G(\overline X)-\Phi(\overline X)A\|_F$ for any $(1+JQ)\times K$ matrix $A$. Taking $A=B$, the matrix of sieve coefficients in \eqref{eq:Gsieve}, the bound reduces to the approximation error $R(\overline X)$, whose $(i,k)$ element is the sum of the $Q$ univariate remainders $R_{kq}(\overline x_{i,q})$. Applying the Cauchy--Schwarz inequality to this sum, $\big(\sum_{q=1}^QR_{kq}\big)^2\le Q\sum_{q=1}^QR_{kq}^2$, and bounding each remainder by its supremum,
\begin{equation}\label{eq:A:a}
\begin{split}
\frac1N\|M_\Phi G(\overline X)\|_F^2&\le\frac1N\|R(\overline X)\|_F^2
=\frac1N\sum_{i=1}^N\sum_{k=1}^K\Big(\sum_{q=1}^QR_{kq}(\overline x_{i,q})\Big)^2\\
&\le\frac QN\sum_{i=1}^N\sum_{k=1}^K\sum_{q=1}^Q\sup_x|R_{kq}(x)|^2=Q\sum_{k,q}\sup_x|R_{kq}(x)|^2=O(J^{-\kappa}),
\end{split}
\end{equation}
where the last equality follows from Assumption~\ref{a:sieve}(ii), since $K$ and $Q$ are fixed. The same argument applies to $m_t(\overline X)$, whose components belong to $\mathcal G$ by Assumption~\ref{a:mund}(ii) and are approximated under Assumption~\ref{a:sieve}(ii).

\emph{(b)} This bound controls the part of $\widetilde\xi_t$ that is absorbed by the projection. Since $P_\Phi$ is symmetric and idempotent, $\|P_\Phi\widetilde\xi_t\|_F^2=\sum_q\widetilde\xi_{t,q}^\top P_\Phi\widetilde\xi_{t,q}$, where $\widetilde\xi_{t,q}$ is the $q$-th column of $\widetilde\xi_t$. Conditionally on $\overline X$, $P_\Phi$ is fixed and, by Assumption~\ref{a:iid}, $\widetilde\xi_{it}$ are independent across units with $E(\widetilde\xi_{it}\mid\overline X)=E(\widetilde\xi_{it}\mid\overline x_i)=0$. Hence, $E(\widetilde\xi_{it,q}\widetilde\xi_{jt,q}\mid\overline X)=0$ for $i\ne j$ and only the diagonal terms survive,
\begin{equation}\label{eq:A:b}
\begin{split}
E\Big(\frac1N\|P_\Phi\widetilde\xi_t\|_F^2\,\Big|\,\overline X\Big)
&=\frac1N\sum_{q=1}^Q\sum_{i,j}(P_\Phi)_{ij}E(\widetilde\xi_{it,q}\widetilde\xi_{jt,q}\mid\overline X)
=\frac1N\sum_{q=1}^Q\sum_{i=1}^N(P_\Phi)_{ii}E(\widetilde\xi_{it,q}^2\mid\overline x_i)\\
&\le\frac{CQ}N\sum_{i=1}^N(P_\Phi)_{ii}=\frac{CQ}N\operatorname{tr}(P_\Phi)=\frac{CQL_N}{N},
\end{split}
\end{equation}
where the inequality uses $(P_\Phi)_{ii}\ge0$ and the bound on the conditional second moments in \eqref{eq:A:mom}. Taking expectations and applying Markov's inequality, for any $M>0$,
\begin{equation}\label{eq:A:markov}
P\Big(\frac1N\|P_\Phi\widetilde\xi_t\|_F^2>M\frac JN\Big)\le\frac{CQL_N}{MJ}\le\frac{C'}{M},
\end{equation}
which can be made arbitrarily small by choosing $M$ large, and \eqref{eq:lb} follows.

\emph{(c)} The argument is the same, now conditioning on the whole path of the regressors, $\mathcal X$. Since $\upsilon_{it}=\gamma_i^\top f_t+u_{it}$, Assumptions~\ref{a:iid}--\ref{a:mund} imply that, conditionally on $\mathcal X$, the $\upsilon_{it}$ are independent across units, have mean zero and have bounded second moments by \eqref{eq:A:mom}. Since $P_\Phi$ is a function of $\overline X$, and therefore of $\mathcal X$, the same steps as in \eqref{eq:A:b} give
\begin{equation}\label{eq:A:c}
E\Big(\frac1N\|P_\Phi\upsilon_t\|^2\,\Big|\,\mathcal X\Big)=\frac1N\sum_{i=1}^N(P_\Phi)_{ii}E(\upsilon_{it}^2\mid\mathcal X)\le\frac{CL_N}{N},
\end{equation}
and \eqref{eq:lc} follows from Markov's inequality.

\emph{(d)} Both terms are products of a matrix that depends only on $\mathcal X$ and the vector $\upsilon_t$. Conditionally on $\mathcal X$, they therefore have mean zero, and their variance depends on $E(\upsilon_t\upsilon_t^\top\mid\mathcal X)$, which is diagonal with elements bounded by $C$ by \eqref{eq:A:mom}, so that $E(\upsilon_t\upsilon_t^\top\mid\mathcal X)\le CI_N$. Using the idempotence of $P_\Phi$ and $M_\Phi$ together with \eqref{eq:la} and \eqref{eq:lb},
\begin{equation}\label{eq:A:d}
\begin{split}
\operatorname{Var}\big(\widetilde\xi_t^\top P_\Phi \upsilon_t\mid\mathcal X\big)&=\widetilde\xi_t^\top P_\Phi E(\upsilon_t\upsilon_t^\top\mid\mathcal X)P_\Phi\widetilde\xi_t\le C\,\widetilde\xi_t^\top P_\Phi\widetilde\xi_t=C\|P_\Phi\widetilde\xi_t\|_F^2=O_p(J),\\
\operatorname{Var}\big(m_t(\overline{X})^\top M_\Phi \upsilon_t\mid\mathcal X\big)&=m_t(\overline{X})^\top M_\Phi E(\upsilon_t\upsilon_t^\top\mid\mathcal X)M_\Phi m_t(\overline{X})\le C\|M_\Phi m_t(\overline{X})\|_F^2=O(NJ^{-\kappa}).
\end{split}
\end{equation}

By the conditional Chebyshev inequality, a term with zero conditional mean is of the order of its conditional standard deviation. Hence $\widetilde\xi_t^\top P_\Phi\upsilon_t=O_p(J^{1/2})$ and $m_t(\overline{X})^\top M_\Phi\upsilon_t=O_p(N^{1/2}J^{-\kappa/2})$, and dividing by $N$ gives \eqref{eq:ld}. \hfill\rule{1ex}{1ex}
\vspace{0.5cm}

\textbf{Proof of Theorem~\ref{th:clt}}: By \eqref{eq:rep}, the expression to analyse is
\begin{equation}\label{eq:A:rep}
\widehat\beta-\beta=\widehat A^{-1}(S_R+S_\upsilon),
\end{equation}
where
\begin{equation*}
\widehat A=\frac1{NT}\sum_{t=1}^TX_t^\top M_\Phi X_t,\qquad S_R=\frac1{NT}\sum_{t=1}^TX_t^\top M_\Phi R(\overline X)f_t,\qquad S_\upsilon=\frac1{NT}\sum_{t=1}^TX_t^\top M_\Phi \upsilon_t .
\end{equation*}

In the following, we will show that $\widehat{A}$ converges to $V_{\widetilde{\xi}}$. Substituting the decomposition $X_t=m_t(\overline{X})+\widetilde{\xi}_t$, using the law of large numbers, \eqref{eq:la}--\eqref{eq:lb} and the Cauchy--Schwarz inequality,
\begin{eqnarray}\label{eq:A:A2}
\nonumber\widehat A&=&\frac1{NT}\sum_{t=1}^T\widetilde\xi_t^\top\widetilde\xi_t-\frac1{NT}\sum_{t=1}^T\widetilde\xi_t^\top P_\Phi\widetilde\xi_t+\frac1{NT}\sum_{t=1}^T\Big[m_t(\overline{X})^\top M_\Phi m_t(\overline{X})+m_t(\overline{X})^\top M_\Phi\widetilde\xi_t+\widetilde\xi_t^\top M_\Phi m_t(\overline{X})\Big]\notag\\
&=&V_{\widetilde\xi}+o_p(1)+O_p(J/N)+O(J^{-\kappa/2})\xrightarrow{p}V_{\widetilde\xi},\label{eq:A:den}
\end{eqnarray}
which is invertible by Assumption~\ref{a:id}, so that $\widehat{A}^{-1}=O_p(1)$.

We next show that the sieve approximation error does not affect the limiting distribution. Since $M_{\Phi}\Phi(\overline{X})=0$, (\ref{eq:Gsieve}) implies $M_\Phi R(\overline X)=M_\Phi G(\overline X)$, so $S_R$ only involves the part of the loadings that the sieve fails to capture. Following \citet{robinson1988} and substituting $X_t=m_t(\overline{X})+\widetilde{\xi}_t$, we split $S_R$ into a product of approximation errors and a term with zero conditional mean,
\begin{equation}\label{eq:A:SR0}
S_R=\frac{1}{NT}\sum_{t=1}^Tm_t(\overline{X})^{\top}M_{\Phi}G(\overline{X})f_t+\frac{1}{NT}\sum_{t=1}^T\widetilde{\xi}_t^{\top}M_{\Phi}G(\overline{X})f_t.
\end{equation}

By the Cauchy-Schwarz inequality and (\ref{eq:la}),
\begin{eqnarray*}
\left\|\frac{1}{NT}\sum_{t=1}^Tm_t^{\top}M_{\Phi}G(\overline{X})f_t\right\| &\leq& \frac{1}{T}\sum_t\left(\frac{1}{N}\|M_{\Phi}m_t(\overline{X})\|_F^2\right)^{1/2}\left(\frac{1}{N}\|M_{\Phi}G(\overline{X})f_t\|^2\right)^{1/2}\\
&=&O(J^{-\kappa/2})O(J^{-\kappa/2})=O(J^{-\kappa}).
\end{eqnarray*}

The second term has zero mean conditionally on $\overline{X}$ and the rows of $\widetilde{\xi}_t$ are independent across units with zero conditional mean by (\ref{eq:A:mom}). Using this condition and (\ref{eq:la}), its conditional variance satisfies
\begin{equation*}
Var(\widetilde{\xi}^{\top}M_{\Phi}G(\overline{X})f_t|\overline{X})\leq C\|M_{\Phi}G(\overline{X})f_t\|^2=O(NJ^{-\kappa}),
\end{equation*}
so that, by the conditional Chebyshev inequality, the second term is $O_p(N^{-1/2}J^{-\kappa/2})$. Combining these results,
\begin{equation}\label{eq:A:SR}
\sqrt{N}\|S_R\|=O(\sqrt{N}J^{-\kappa})+O_p(J^{-\kappa/2})=o_p(1)
\end{equation}
by Assumption \ref{a:sieve}, since $J\to\infty$.

Considering now the stochastic term, by \eqref{eq:ld}, $J/N\to0$ and the definition of $\chi_i$,
\begin{equation}\label{eq:A:Sv}
S_\upsilon=\frac1{NT}\sum_{t=1}^T\widetilde\xi_t^\top \upsilon_t-\frac1{NT}\sum_{t=1}^T\widetilde\xi_t^\top P_\Phi \upsilon_t+\frac1{NT}\sum_tm_t(\overline{X})^\top M_\Phi \upsilon_t
=\frac1N\sum_{i=1}^N\chi_i+o_p(N^{-1/2}),
\end{equation}
where the first component is the term that would be obtained if $m_t$ were known, the second reflects the estimation of the projection and is $o_p(N^{-1/2})$ by (\ref{eq:ld}), since $J/N\to0$, while the third term stems from the approximation of $m_t$ by the sieve and is $o_p(N^{-1/2})$ by (\ref{eq:ld}). Therefore, $\sqrt{N}(\widehat{\beta}-\beta)$ is asymptotically equivalent to $V_{\widetilde{\xi}}^{-1}N^{-1/2}\sum_{i=1}^N\chi_i$.

It remains to derive the limiting distribution of this leading term. Conditionally on $F$, each $\chi_i$ is a function of $(x_{i1},\ldots,x_{iT},\lambda_i,u_{i1},\ldots,u_{iT})$, so the $\chi_i$ are $i.i.d.$ by Assumption \ref{a:iid}. Their mean is zero because both sources of noise are mean-independent of the path of the regressors. Indeed, since $\widetilde{\xi}_{it}$ is a function of $(x_{i1},\ldots,x_{iT})$, the law of iterated expectations gives
\begin{equation}\label{eq:A:mean}
E(\chi_i)=\frac1T\sum_{t=1}^TE\big[\widetilde\xi_{it}f_t^\top E(\gamma_i\mid x_{i1},\dots,x_{iT},F)\big]+\frac1T\sum_{t=1}^TE\big[\widetilde\xi_{it}E(u_{it}\mid x_{i1},\dots,x_{iT},\lambda_i,F)\big]=0.
\end{equation}

Expanding the outer product of $\chi_i$, its variance is the sum of the contribution of the unexplained loadings, $V_{\Gamma}$, the contribution of the idiosyncratic errors, $V_u$, and the cross products between both sources. Hence, conditioning on $(x_{i1},\ldots,x_{iT},\lambda_i,F)$ shows that the latter vanish by Assumption \ref{a:exo},
\begin{equation}\label{eq:A:var}
E\big(\chi_i\chi_i^\top\big)=V_\Gamma+V_u+D+D^\top=V_\Gamma+V_u,
\end{equation}
where $D=T^{-2}\sum_{t=1}^T\sum_{s=1}^TE\big[\widetilde\xi_{it}\widetilde\xi_{is}^\top(\gamma_i^\top f_t)\,E(u_{is}\mid x_{i1},\dots,x_{iT},\lambda_i,F)\big]=0,\notag$ and $E(\chi_i\chi_i^{\top})=V_{\Gamma}+V_u$ is finite by the moment conditions of Assumption \ref{a:iid}. The multivariate Lindeberg-Lévy theorem then gives $N^{-1/2}\sum_{i=1}^N\chi_i\xrightarrow{d}N(0,V_\Gamma+V_u)$.

Collecting the previous results, (\ref{eq:A:den}) and (\ref{eq:A:SR}) imply that $\widehat{A}^{-1}=V_{\widetilde{\xi}}^{-1}+o_p(1)$ and $\sqrt{N}S_R=o_p(1)$, while (\ref{eq:A:Sv}) shows that $\sqrt{N}S_{\upsilon}$ is asymptotically equivalent to $N^{-1/2}\sum_{i=1}^N\chi_i$, whose limiting distribution is given above. Substituting these results into (\ref{eq:A:rep}) and applying Slutsky's theorem 
\begin{equation}\label{eq:A:lin}
\sqrt N(\widehat\beta-\beta)=V_{\widetilde\xi}^{-1}\frac1{\sqrt N}\sum_{i=1}^N\chi_i+o_p(1)\xrightarrow{d}N\big(0,V_{\widetilde\xi}^{-1}(V_\Gamma+V_u)V_{\widetilde\xi}^{-1}\big).
\end{equation}

Two special cases of Remark \ref{rem:esf} follow directly from the expressions in (\ref{eq:V}). If $\gamma_i\equiv0$, the unexplained loadings disappear from $\chi_i$ and $V_{\Gamma}=0$. If, in addition, $E(u_{it}u_{is}|\widetilde{\xi}_{i1},\ldots,\widetilde{\xi}_{iT})=\sigma^2\mathbf 1\{t=s\}$, the law of iterated expectations eliminates the terms with $t\neq s$ in $V_u$ so that $V_u=T^{-2}\sum_{t=1}^T\sigma^2E(\widetilde{\xi}_{it}\widetilde{\xi}_{it}^{\top})=\sigma^2T^{-1}V_{\widetilde{\xi}}$, and the asymptotic variance reduces to $\sigma^2T^{-1}V_{\widetilde{\xi}}^{-1}$.\hfill\rule{1ex}{1ex}
\vspace{0.5cm}

\textbf{Proof of Proposition~\ref{prop:var}}: The proof proceeds in two steps. We first show that the outer matrix of the sandwich is consistent, and then that the feasible scores $\widehat\chi_i$ are close enough to the infeasible ones $\chi_i$ for $\widehat\Omega$ to inherit the limit of $N^{-1}\sum_{i=1}^N\chi_i\chi_i^\top$. Since $M_\Phi$ is symmetric and idempotent, $\widehat V_{\widetilde\xi}=(NT)^{-1}\sum_{t=1}^TX_t^\top M_\Phi X_t=\widehat A$, which converges in probability to $V_{\widetilde\xi}$ by \eqref{eq:A:den}.

On its part, the scores $\widehat\chi_i$ differ from $\chi_i$ for two reasons. First, $\widehat\xi_{it}$ is obtained by projecting $x_{it}$ on the sieve space rather than by subtracting the unknown $m_t(\overline x_i)$. Second, $\widehat\upsilon_{it}$ depends on $\widehat\beta$ and retains the part of the loadings and of the errors that the projection does not remove. Since $M_\Phi X_t=\widetilde\xi_t-P_\Phi\widetilde\xi_t+M_\Phi m_t(\overline X)$ and $M_\Phi(y_t-X_t\widehat\beta)=-M_\Phi X_t(\widehat\beta-\beta)+M_\Phi G(\overline X)f_t+\upsilon_t-P_\Phi\upsilon_t$, both discrepancies can be written as
\begin{align}
\widehat\xi_{it}&=\widetilde\xi_{it}-r_{it},& r_t&=P_\Phi\widetilde\xi_t-M_\Phi m_t(\overline X),& \tfrac1N\textstyle\sum_i\|r_{it}\|^2&=O_p(J/N+J^{-\kappa}),\label{eq:A:r}\\
\widehat \upsilon_{it}&=\upsilon_{it}-\widehat\xi_{it}^\top(\widehat\beta-\beta)+a_{it},& a_t&=M_\Phi G(\overline X)f_t-P_\Phi \upsilon_t,& \tfrac1N\textstyle\sum_ia_{it}^2&=O_p(J/N+J^{-\kappa}),\label{eq:A:a2}
\end{align}
where $r_{it}$ and $a_{it}$ denote the $i$-th rows of $r_t$ and $a_t$, and the rates follow from \eqref{eq:la}--\eqref{eq:lc} and the inequality $\|A+B\|^2\le2\|A\|^2+2\|B\|^2$. Substituting \eqref{eq:A:r} and \eqref{eq:A:a2} into $\widehat\chi_i=T^{-1}\sum_t\widehat\xi_{it}\widehat\upsilon_{it}$ and collecting terms, the feasible score equals the infeasible one plus two perturbations, one due to the estimation of $\beta$ and another, $\rho_i$, due to the projection,
\begin{equation}\label{eq:A:Zhat}
\widehat\chi_i=\chi_i-\Big(\frac1T\sum_{t=1}^T\widehat\xi_{it}\widehat\xi_{it}^\top\Big)(\widehat\beta-\beta)+\rho_i,\qquad
\rho_i=\frac1T\sum_{t=1}^T\big(\widetilde\xi_{it}a_{it}-r_{it}\upsilon_{it}-r_{it}a_{it}\big).
\end{equation}
It suffices to show that both perturbations are negligible in mean square.

Since $\rho_i$ contains products of $r_{it}$ and $a_{it}$ with variables that are not bounded, we need control over their fourth moments. Using $\sum_{i=1}^Nc_i^2\le(\sum_{i=1}^Nc_i)^2$ for nonnegative $c_i$, together with \eqref{eq:A:r}, \eqref{eq:A:a2}, $J^2/N\to0$ and $\sqrt NJ^{-\kappa}\to0$,
\begin{equation}\label{eq:A:four}
\frac1N\sum_{i=1}^N\|r_{it}\|^4\le N\Big(\frac1N\sum_{i=1}^N\|r_{it}\|^2\Big)^2=O_p\Big(\frac{J^2}N+NJ^{-2\kappa}\Big)=o_p(1),\qquad \frac1N\sum_{i=1}^Na_{it}^4=o_p(1),
\end{equation}
where the second bound follows in the same way. The product $r_{it}\upsilon_{it}$ is handled by conditioning instead. Since $r_{it}$ is a function of $\mathcal X$, \eqref{eq:A:mom} gives $E(N^{-1}\sum_{i=1}^N\|r_{it}\|^2\upsilon_{it}^2\mid\mathcal X)\le CN^{-1}\sum_{i=1}^N\|r_{it}\|^2=o_p(1)$, so that $N^{-1}\sum_{i=1}^N\|r_{it}\|^2\upsilon_{it}^2=o_p(1)$ by the conditional Markov inequality. Applying $(a+b+c)^2\le3(a^2+b^2+c^2)$ and Jensen's inequality over $t$, and then the Cauchy--Schwarz inequality to the remaining products,
\begin{equation}\label{eq:A:rho}
\begin{split}
\frac1N\sum_{i=1}^N\|\rho_i\|^2\le\frac3T\sum_{t=1}^T\bigg[&\Big(\frac1N\sum_{i=1}^N\|\widetilde\xi_{it}\|^4\Big)^{1/2}\Big(\frac1N\sum_{i=1}^Na_{it}^4\Big)^{1/2}+\frac1N\sum_{i=1}^N\|r_{it}\|^2\upsilon_{it}^2\\
&+\Big(\frac1N\sum_{i=1}^N\|r_{it}\|^4\Big)^{1/2}\Big(\frac1N\sum_{i=1}^Na_{it}^4\Big)^{1/2}\bigg]=o_p(1),
\end{split}
\end{equation}
since $N^{-1}\sum_i\|\widetilde\xi_{it}\|^4=O_p(1)$ by the finite fourth moments of Assumption~\ref{a:iid}.

By $\|\widehat\xi_{it}\|^4\le8(\|\widetilde\xi_{it}\|^4+\|r_{it}\|^4)$ and \eqref{eq:A:four}, the fourth moments of the projected regressors are bounded, $(NT)^{-1}\sum_{i=1}^N\sum_{t=1}^T\|\widehat\xi_{it}\|^4=O_p(1)$. Hence, by Jensen's inequality and Theorem~\ref{th:clt},
\begin{equation}\label{eq:A:mid}
\frac1N\sum_{i=1}^N\Big\|\Big(\frac1T\sum_{t=1}^T\widehat\xi_{it}\widehat\xi_{it}^\top\Big)(\widehat\beta-\beta)\Big\|^2\le\|\widehat\beta-\beta\|^2\,\frac1{NT}\sum_{i=1}^N\sum_{t=1}^T\|\widehat\xi_{it}\|^4=O_p(N^{-1})\cdot O_p(1)=O_p(N^{-1}).
\end{equation}

Then, by \eqref{eq:A:Zhat}--\eqref{eq:A:mid}, $N^{-1}\sum_{i=1}^N\|\widehat\chi_i-\chi_i\|^2=o_p(1)$. Writing $\widehat\chi_i\widehat\chi_i^\top-\chi_i\chi_i^\top=(\widehat\chi_i-\chi_i)(\widehat\chi_i-\chi_i)^\top+(\widehat\chi_i-\chi_i)\chi_i^\top+\chi_i(\widehat\chi_i-\chi_i)^\top$ and applying the Cauchy--Schwarz inequality,
\begin{equation}\label{eq:A:Omega}
\Big\|\widehat\Omega-\frac1N\sum_{i=1}^N\chi_i\chi_i^\top\Big\|_F\le\frac1N\sum_{i=1}^N\|\widehat\chi_i-\chi_i\|^2+2\Big(\frac1N\sum_{i=1}^N\|\widehat\chi_i-\chi_i\|^2\Big)^{1/2}\Big(\frac1N\sum_{i=1}^N\|\chi_i\|^2\Big)^{1/2}=o_p(1),
\end{equation}
since $N^{-1}\sum_{i=1}^N\|\chi_i\|^2=O_p(1)$. Because the $\chi_i\chi_i^\top$ are i.i.d.\ with mean $V_\Gamma+V_u$ by \eqref{eq:A:var}, the law of large numbers gives $N^{-1}\sum_{i=1}^N\chi_i\chi_i^\top\xrightarrow{p}V_\Gamma+V_u$, and therefore $\widehat\Omega\xrightarrow{p}V_\Gamma+V_u$. The convergence of $\widehat V=\widehat V_{\widetilde\xi}^{-1}\widehat\Omega\widehat V_{\widetilde\xi}^{-1}$ follows from the continuous mapping theorem. Finally, since $c^\top\widehat Vc\xrightarrow{p}c^\top V_{\widetilde\xi}^{-1}(V_\Gamma+V_u)V_{\widetilde\xi}^{-1}c>0$, the studentised statistic is asymptotically standard normal by Theorem~\ref{th:clt} and Slutsky's theorem. \hfill\rule{1ex}{1ex}
\vspace{0.5cm}

\textbf{Proof of Corollary \ref{cor1}}: Since $y_t$ is affine in $a$ and the regressors, the projection and the remaining primitives do not depend on $a$, (\ref{eq:A:rep}) gives $\widehat{\beta}(a)-\beta=\widehat{A}^{-1}(S_R+S_u+aS_{\eta})$, where $S_u$ and $S_{\eta}$ are defined as $S_{\upsilon}$ with $\upsilon_t$ replaced by $u_t$ and by $Hf_t$, where $H$ stacks the $\eta_i^{\top}$. Both $u_t$ and $Hf_t$ satisfy (\ref{eq:A:mom}), so the arguments leading to (\ref{eq:A:Sv}) apply to each of them, with scores $\chi_i^u=T^{-1}\sum_{t=1}^T\widetilde{\xi}_{it}u_{it}$ and $\chi_i^{\eta}=T^{-1}\sum_{t=1}^T\widetilde{\xi}_{it}\eta_i^{\top}f_t$. Hence, 
\begin{equation}\label{app:cor1}
\sqrt{N}c^{\top}(\widehat{\beta}(a)-\beta)=c^{\top}V_{\widetilde{\xi}}^{-1}(W_N^u+aW_N^{\eta})+r_N^{(0)}+ar_N^{(1)},\qquad (W_N^u,W_N^{\eta})=\frac{1}{\sqrt{N}}\sum_{i=1}^N(\chi_i^u,\chi_i^{\eta}),
\end{equation}
where $r_N^{(0)}$ and $r_N^{(1)}$ do not depend on $a$ and are $o_p(1)$ by (\ref{eq:A:A2}), (\ref{eq:A:SR}), and (\ref{eq:A:Sv}). Therefore, $\sup_{a\in[0,\overline{a}]}|r_N^{(0)}+ar_N^{(1)}|=o_p(1)$. By the multivariate central limit theorem, $(W_N^u,W_N^{\eta})$ converges to a centred normal vector with $Var(W^u)=V_u$, $Var(W^{\eta})=V_{\eta}$ and $Cov(W^u,W^{\eta})=E(\chi_i^u\chi_i^{\eta\top})=0$ by Assumption \ref{a:exo}. 

Similarly, $\widehat{\beta}(a)=\widehat{\beta}(0)+ab_N$ with $b_N$ independent of $a$, so the residuals and the feasible scores are affine in $a$, $\widehat{\chi}(a)=\widehat{\chi}_i^{(0)}+a\widehat{\chi}_i^{(1)}$, and
\begin{equation}\label{app:cor2}
\widehat{\Omega}(a)=\widehat{\Omega}_{00}+a(\widehat{\Omega}_{01}+\widehat{\Omega}_{01}^{\top})+a^2\widehat{\Omega}_{11},\qquad \widehat{\Omega}_{kl}=\frac{1}{N}\sum_{i=1}^N\widehat{\chi}_i^{(k)}\widehat{\chi}_i^{(l)\top}.
\end{equation}

Applying the proof of Proposition \ref{prop:var} at $a=0$ and at $a=1$ gives $N^{-1}\sum_{i=1}^N\|\widehat{\chi}_i^{(0)}-\chi_i^u\|^2=o_p(1)$ and $N^{-1}\sum_{i=1}^N\|\widehat{\chi}_i^{(0)}+\widehat{\chi}_i^{(1)}-\chi_i^u-\chi_i^{\eta}\|^2=o_p(1)$. As in (\ref{eq:A:Omega}), the law of large numbers then yields $\widehat{\Omega}_{00}\to^p V_u$, $\widehat{\Omega}_{11}\to^p V_{\eta}$ and $\widehat{\Omega}_{01}\to^p0$, so that $\sup_{a\in[0,\overline{a}]}\|\widehat{V}(a)-V(a)\|=o_p(1)$, since the coefficients in (\ref{app:cor2}) do not depend on $a$.

Let $t_N(a)$ denote the studentised statistics, and let $a_N\in[0,\overline{a}]$ be any sequence. Every subsequence has a further subsequence along which $a_N\to a^*\in[0,\overline{a}]$. Along it, by (\ref{app:cor1}), the uniform consistency of $\widehat{V}(a)$ and $\inf_ac^{\top}V(a)c>0$,
\begin{eqnarray*}
t_N(a_N)=\frac{c^{\top}V_{\widetilde{\xi}}^{-1}(W_N^u+a_NW_N^{\eta})+o_p(1)}{(c^{\top}V(a_N)c+o_p(1))^{1/2}}\to^d\frac{c^{\top}V_{\widetilde{\xi}}^{-1}(W^u+a^*W^{\eta})}{(c^{\top}V(a^*)c)^{1/2}}\sim N(0,1).
\end{eqnarray*}

Hence, $P_{a_N}(t_N(a_N)\leq z)\to\Phi(z)$ for every $z$, uniformly in $z$ by Pólya's theorem. Since the sequence $a_N$ is arbitrary, choosing it to attain the supremum over $a$ up to $1/N$ proves the corollary.  \hfill\rule{1ex}{1ex}
\vspace{0.5cm}

\textbf{Proof of Proposition~\ref{prop:boot}}: The bootstrap statistic is a weighted sum of the feasible scores, with independent multipliers as weights. The proof shows that, conditionally on the data, this sum satisfies a central limit theorem with the same variance as $N^{-1/2}\sum_i\chi_i$. Let $\mathcal D_N$ denote the sample and let $E^*$ and $\operatorname{Var}^*$ denote expectation and variance conditional on $\mathcal D_N$. By \eqref{eq:boot}, and since the multipliers are independent of the data with mean zero and unit variance,
\begin{equation}\label{eq:A:boot}
\sqrt N(\widehat\beta^*-\widehat\beta)=\widehat V_{\widetilde\xi}^{-1}S_N^*,\qquad S_N^*=\frac1{\sqrt N}\sum_{i=1}^N\omega_i\widehat\chi_i,\qquad E^*S_N^*=0,\qquad \operatorname{Var}^*(S_N^*)=\widehat\Omega\xrightarrow{p}V_\Gamma+V_u,
\end{equation}
where the convergence follows from Proposition~\ref{prop:var}. Thus the bootstrap reproduces the plug-in variance exactly, and it remains to verify that no single unit dominates the sum.

Focusing on the negligibility of the individual scores, we have that $\|\chi_i\|^2$ are i.i.d.\ with finite mean, so $N^{-1}\max_i\|\chi_i\|^2\to0$ almost surely. Bounding the maximum of the discrepancies by their sum and using $N^{-1}\sum_{i=1}^N\|\widehat\chi_i-\chi_i\|^2=o_p(1)$, established in the proof of Proposition~\ref{prop:var},
\begin{equation}\label{eq:A:max}
\frac1N\max_i\|\widehat\chi_i\|^2\le\frac2N\max_i\|\chi_i\|^2+\frac2N\sum_{i=1}^N\|\widehat\chi_i-\chi_i\|^2=o_p(1).
\end{equation}

By the Cramér--Wold device, it suffices to consider linear combinations. Fix $a\in\mathbb R^Q$ and let $c_{Ni}=N^{-1/2}a^\top\widehat\chi_i$, which are fixed given $\mathcal D_N$. Then $a^\top S_N^*=\sum_{i=1}^N\omega_ic_{Ni}$ is a sum of independent terms with mean zero and variance $\sum_{i=1}^Nc_{Ni}^2=a^\top\widehat\Omega a$, and $\max_i|c_{Ni}|\le\|a\|(N^{-1}\max_i\|\widehat\chi_i\|^2)^{1/2}=o_p(1)$ by \eqref{eq:A:max}. Let $\eta>0$ be such that $E|\omega_1|^{2+\eta}<\infty$, which holds for the Rademacher, Mammen and normal laws. Since $|\omega_ic_{Ni}|^\eta/\delta^\eta\ge1$ on the event $\{|\omega_ic_{Ni}|>\delta\}$, the Lindeberg condition holds for every $\delta>0$,
\begin{equation}\label{eq:A:lind}
\sum_{i=1}^NE^*\big[\omega_i^2c_{Ni}^2\,\mathbf 1\{|\omega_ic_{Ni}|>\delta\}\big]\le\frac{E|\omega_1|^{2+\eta}}{\delta^\eta}\sum_{i=1}^N|c_{Ni}|^{2+\eta}\le\frac{E|\omega_1|^{2+\eta}}{\delta^\eta}\Big(\max_i|c_{Ni}|\Big)^\eta\sum_{i=1}^Nc_{Ni}^2=o_p(1).
\end{equation}
The Lindeberg--Feller theorem gives $a^\top S_N^*\xrightarrow{d}N\big(0,a^\top(V_\Gamma+V_u)a\big)$ conditionally on $\mathcal D_N$, in probability, and, since $a$ is arbitrary, $S_N^*\xrightarrow{d}N(0,V_\Gamma+V_u)$.

Finally, since $\widehat V_{\widetilde\xi}^{-1}\xrightarrow{p}V_{\widetilde\xi}^{-1}$, the conditional version of Slutsky's theorem yields
\begin{equation}\label{eq:A:bootlim}
\sqrt N(\widehat\beta^*-\widehat\beta)\xrightarrow{d}N\big(0,V_{\widetilde\xi}^{-1}(V_\Gamma+V_u)V_{\widetilde\xi}^{-1}\big),
\end{equation}
conditionally on $\mathcal D_N$ in probability, which is the limiting distribution of $\sqrt N(\widehat\beta-\beta)$ in Theorem~\ref{th:clt}. When $V_\Gamma+V_u$ is positive definite, this limit has a continuous distribution function, and Pólya's theorem turns the pointwise convergence of the distribution functions into the uniform convergence stated in the proposition.

For the percentile-$t$ interval, it remains to show that the bootstrap variance estimator is consistent. Let $\Delta^*=\widehat\beta^*-\widehat\beta$ and $\widehat\Omega^*=N^{-1}\sum_i\widehat\chi_i^*\widehat\chi_i^{*\top}$, with $\widehat\chi_i^*=\omega_i\widehat\chi_i-\widehat H_i\Delta^*$. Then $\widehat\Omega^*=A^*-C^*-C^{*\top}+B^*$, where
\[
A^*=\frac1N\sum_{i=1}^N\omega_i^2\widehat\chi_i\widehat\chi_i^\top,\qquad B^*=\frac1N\sum_{i=1}^N\widehat H_i\Delta^*\Delta^{*\top}\widehat H_i,\qquad C^*=\frac1N\sum_{i=1}^N\omega_i\widehat H_i\Delta^*\widehat\chi_i^\top .
\]
Since $E^*(\omega_i^2)=1$, $E^*A^*=\widehat\Omega$ and, since $E\omega_1^4<\infty$,
\[
E^*\|A^*-\widehat\Omega\|_F^2=\frac{\operatorname{Var}(\omega_1^2)}{N^2}\sum_{i=1}^N\|\widehat\chi_i\|^4\le\operatorname{Var}(\omega_1^2)\Big(\frac1N\max_i\|\widehat\chi_i\|^2\Big)\Big(\frac1N\sum_{i=1}^N\|\widehat\chi_i\|^2\Big)=o_p(1)
\]
by \eqref{eq:A:max} and Proposition~\ref{prop:var}. Moreover, $\|B^*\|_F\le\|\Delta^*\|^2N^{-1}\sum_{i=1}^N\|\widehat H_i\|_F^2$, where $N^{-1}\sum_{i=1}^N\|\widehat H_i\|_F^2\le(NT)^{-1}\sum_{i=1}^N\sum_{t=1}^T\|\widehat\xi_{it}\|^4=O_p(1)$, as shown in the proof of Proposition~\ref{prop:var}, and $\Delta^*=O_{p^*}(N^{-1/2})$ by \eqref{eq:A:boot}. Hence $B^*=o_{p^*}(1)$, and by the Cauchy--Schwarz inequality $\|C^*\|_F\le\|A^*\|_F^{1/2}\|B^*\|_F^{1/2}=o_{p^*}(1)$. Therefore $\widehat\Omega^*\to V_\Gamma+V_u$ in probability conditionally on $\mathcal D_N$, in probability. Since the regressors are not resampled, $\widehat V^*=\widehat V_{\widetilde\xi}^{-1}\widehat\Omega^*\widehat V_{\widetilde\xi}^{-1}\to V_{\widetilde\xi}^{-1}(V_\Gamma+V_u)V_{\widetilde\xi}^{-1}$, and the conditional Slutsky theorem together with \eqref{eq:A:bootlim} gives $\sqrt N\,c^\top\Delta^*/(c^\top\widehat V^*c)^{1/2}\xrightarrow{d}N(0,1)$ conditionally on $\mathcal D_N$, in probability, for every fixed $c$ as in Proposition~\ref{prop:var}. By Proposition~\ref{prop:var}, the original studentised statistic has the same limit, and Pólya's theorem yields the uniform convergence of the distribution functions, which establishes the validity of the percentile-$t$ intervals. \hfill\rule{1ex}{1ex}
\vspace{0.5cm}

\section*{Appendix B: Data and additional results}
\addcontentsline{toc}{section}{Appendix B: Data and additional results}

\subsection*{B.1. Sample}

The sample includes 18 EU countries, namely Austria, Belgium, Bulgaria, Czechia, Denmark, Finland, France, Germany, Greece, Hungary, Italy, Latvia, the Netherlands, Portugal, Romania, Slovakia, Spain and Sweden. Manufacturing is divided into 12 industries of the NACE Rev.~2 classification, C10--C12, C13--C15, C16--C18, C20, C21, C22--C23, C24--C25, C26, C27, C28, C29--C30 and C31--C33. Where the two sources report divisions at different levels of aggregation, tax payments are summed over the NACE divisions that make up each industry. Coke and refined petroleum (C19) is excluded because its value added is zero or negative in several countries and years. Country--industry pairs with missing values in any sub-period are dropped, which leaves a balanced panel of $N=210$ units observed over $T=5$ sub-periods. The share of intangible capital is available for 115 units in 11 countries, which form the sample of Model~(2).

\subsection*{B.2. Variables}

Labour productivity is real gross value added at 2015 prices divided by total hours worked by persons engaged, both from the EUKLEMS \& INTANProd database \citep{bontadini2023}. Since capital stocks by industry are not available for all countries, fixed capital is constructed by the perpetual inventory method from real gross fixed capital formation since 1995, with a depreciation rate of 8\,\% in the baseline and of 6\,\% and 10\,\% in Models~(4) and (5). Capital per hour is the resulting stock divided by hours worked. Value added and capital are converted from national currency into euros with the average 2015 exchange rate of the European Central Bank, so that both variables are measured in 2015 euros per hour and are comparable across countries. Both enter the model in logarithms.

Environmental taxes paid by each industry, and their energy component, are taken from the environmental tax accounts of Eurostat (\texttt{env\_ac\_taxind2}), which report them in millions of euros. They are converted into national currency with annual exchange rates (Eurostat, \texttt{ert\_bil\_eur\_a}), so that the numerator and the denominator of $ET_{it}$ are expressed in the same currency. Since $ET_{it}$ is a ratio, it is unit-free and directly comparable across countries. Tax intensity is defined as tax payments as a percentage of the average gross value added at current prices in 2008--2010. A fixed denominator prevents shocks to value added from moving $ET_{it}$ and $y_{it}$ in opposite directions, which would bias the estimated effect downwards. R\&D intensity is R\&D investment as a percentage of gross value added at current prices, and the intangible share is the ratio of the intangible capital stock to the total capital stock, both from EUKLEMS \& INTANProd. All variables are averaged over the five sub-periods 2008--2010, 2011--2013, 2014--2016, 2017--2019 and 2020--2021. Averaging attenuates measurement error in annual tax payments and removes most short-run cyclical variation.

\subsection*{B.3. Number of basis functions}

Table~\ref{tab:J} reports the estimates for fixed values of $J$ between 3 and 9.

\begin{table}[ht]\centering\small
\caption{Sensitivity of the estimates to the number of basis functions $J$}\label{tab:J}
\setlength{\tabcolsep}{5pt}
\begin{tabular}{llrrrrrrr}
\toprule
Model & Variable & $J=3$ & $J=4$ & $J=5$ & $J=6$ & $J=7$ & $J=8$ & $J=9$\\
\midrule
(1) & $ET$ & 0.009 & 0.010 & 0.008 & 0.008 & 0.008 & 0.007 & 0.007\\
(1) & $k$ ($\delta=0.08$) & 0.254 & 0.257 & 0.260 & 0.281 & 0.290 & 0.297 & 0.297\\[2pt]
(2) & $ET$ & 0.019 & 0.014 & 0.007 & 0.009 & 0.009 & 0.007 & 0.003\\
(2) & $k$ ($\delta=0.08$) & 0.159 & 0.142 & 0.173 & 0.143 & 0.123 & 0.127 & 0.124\\
(2) & R\&D intensity & -0.021 & -0.023 & -0.025 & -0.024 & -0.024 & -0.025 & -0.025\\
(2) & Intangible share & -0.006 & -0.051 & 0.101 & -0.019 & -0.025 & 0.006 & 0.047\\[2pt]
(3) & $ET^{\text{energy}}$ & 0.010 & 0.011 & 0.009 & 0.009 & 0.009 & 0.009 & 0.008\\
(3) & $k$ ($\delta=0.08$) & 0.255 & 0.255 & 0.256 & 0.278 & 0.282 & 0.282 & 0.285\\[2pt]
(4) & $ET$ & 0.009 & 0.010 & 0.008 & 0.008 & 0.007 & 0.007 & 0.007\\
(4) & $k$ ($\delta=0.06$) & 0.279 & 0.287 & 0.295 & 0.309 & 0.320 & 0.324 & 0.330\\[2pt]
(5) & $ET$ & 0.009 & 0.010 & 0.008 & 0.008 & 0.008 & 0.007 & 0.008\\
(5) & $k$ ($\delta=0.10$) & 0.228 & 0.226 & 0.226 & 0.249 & 0.258 & 0.264 & 0.261\\
\bottomrule
\end{tabular}

\smallskip
\begin{minipage}{0.9\textwidth}\footnotesize
Notes: Estimates for fixed $J$. Cross-validation selects $J=3$ in Models (1), (2), (4), (5) and $J=4$ in Model (3). For Models~(1) and (3)--(5), the estimates for $J=10,\dots,15$ lie between 0.007 and 0.010 for the tax coefficients and between 0.259 and 0.336 for capital.
\end{minipage}
\end{table}

\section*{Appendix C: Additional simulation results}\label{sec:additional_simulation}
\addcontentsline{toc}{section}{Appendix C: Additional simulation results}

This appendix reports the RMSE of the estimators of $\beta_1$ under heteroskedastic and serially correlated errors (Table~\ref{tab:sim_rmse_E2_b1}) and the empirical coverage of nominal 95\% intervals for $\beta_1$ with $T=10$ (Table~\ref{tab:sim_cov95_b1_T10}).

\begin{table}[htbp]\centering\footnotesize
\caption{RMSE of the estimators of $\beta_1$, errors heteroskedastic and serially correlated (E2)}
\label{tab:sim_rmse_E2_b1}
\setlength{\tabcolsep}{4pt}
\begin{tabular}{llcccccccc}
\toprule
 & & \multicolumn{4}{c}{$T=5$} & \multicolumn{4}{c}{$T=10$} \\
\cmidrule(lr){3-6}\cmidrule(lr){7-10}
 & $N$ & NPM & Oracle & Lin.\ Mundlak & CCEP & NPM & Oracle & Lin.\ Mundlak & CCEP \\
\midrule
S1, $\sigma^2_\gamma=0$ & 50 & 0.087 & 0.084 & 0.102 & 0.124 & 0.079 & 0.070 & 0.098 & 0.084 \\
 & 100 & 0.059 & 0.060 & 0.072 & 0.086 & 0.051 & 0.050 & 0.074 & 0.055 \\
 & 200 & 0.041 & 0.042 & 0.053 & 0.057 & 0.034 & 0.035 & 0.061 & 0.039 \\
 & 500 & 0.026 & 0.027 & 0.037 & 0.036 & 0.021 & 0.022 & 0.050 & 0.023 \\
 & 1000 & 0.017 & 0.019 & 0.029 & 0.024 & 0.015 & 0.016 & 0.046 & 0.016 \\
\addlinespace
S2, $\sigma^2_\gamma=0.1$ & 50 & 0.090 & 0.089 & 0.104 & 0.129 & 0.084 & 0.076 & 0.100 & 0.079 \\
 & 100 & 0.064 & 0.064 & 0.076 & 0.086 & 0.055 & 0.051 & 0.076 & 0.056 \\
 & 200 & 0.041 & 0.047 & 0.053 & 0.058 & 0.038 & 0.036 & 0.062 & 0.039 \\
 & 500 & 0.027 & 0.029 & 0.038 & 0.036 & 0.022 & 0.023 & 0.050 & 0.024 \\
 & 1000 & 0.018 & 0.022 & 0.029 & 0.025 & 0.016 & 0.016 & 0.045 & 0.018 \\
\addlinespace
S2, $\sigma^2_\gamma=0.25$ & 50 & 0.101 & 0.101 & 0.110 & 0.139 & 0.087 & 0.083 & 0.104 & 0.084 \\
 & 100 & 0.067 & 0.074 & 0.079 & 0.089 & 0.062 & 0.059 & 0.080 & 0.055 \\
 & 200 & 0.045 & 0.052 & 0.058 & 0.058 & 0.042 & 0.041 & 0.065 & 0.037 \\
 & 500 & 0.027 & 0.032 & 0.038 & 0.036 & 0.025 & 0.025 & 0.050 & 0.024 \\
 & 1000 & 0.019 & 0.022 & 0.030 & 0.026 & 0.017 & 0.018 & 0.046 & 0.018 \\
\addlinespace
S3, $\sigma^2_\gamma=0.1$ & 50 & 0.088 & 0.086 & 0.086 & 0.157 & 0.070 & 0.068 & 0.068 & 0.094 \\
 & 100 & 0.058 & 0.057 & 0.057 & 0.096 & 0.049 & 0.048 & 0.048 & 0.061 \\
 & 200 & 0.039 & 0.039 & 0.039 & 0.065 & 0.035 & 0.035 & 0.035 & 0.041 \\
 & 500 & 0.025 & 0.025 & 0.025 & 0.036 & 0.022 & 0.022 & 0.022 & 0.025 \\
 & 1000 & 0.018 & 0.018 & 0.018 & 0.026 & 0.015 & 0.015 & 0.015 & 0.017 \\
\bottomrule
\end{tabular}
\begin{minipage}{0.95\linewidth}\footnotesize\smallskip
\textit{Notes:} S1, S2: nonlinear $g$; S3: linear $g$. NPM: $J$ by 5-fold cross-validation. Oracle: projection on the true $G(\overline X)$. Lin.\ Mundlak: basis $[1,\overline x_i^\top]$. CCEP: pooled CCE. 1000 replications.
\end{minipage}
\end{table}

\begin{table}[htbp]\centering\footnotesize
\caption{Empirical coverage of nominal 95\% intervals for $\beta_1$, $T=10$}
\label{tab:sim_cov95_b1_T10}
\setlength{\tabcolsep}{4pt}
\begin{tabular}{llccccccccc}
\toprule
 & & \multicolumn{3}{c}{E1} & \multicolumn{3}{c}{E2} & \multicolumn{3}{c}{E3} \\
\cmidrule(lr){3-5}\cmidrule(lr){6-8}\cmidrule(lr){9-11}
$\sigma^2_\gamma$ & $N$ & Plug-in & Perc.-$t$ & Length & Plug-in & Perc.-$t$ & Length & Plug-in & Perc.-$t$ & Length \\
\midrule
0 & 50 & 0.893 & 0.900 & 1.03 & 0.904 & 0.909 & 1.02 & 0.914 & 0.914 & 1.02 \\
 & 100 & 0.934 & 0.943 & 1.02 & 0.924 & 0.931 & 1.01 & 0.922 & 0.925 & 1.01 \\
 & 200 & 0.947 & 0.949 & 1.01 & 0.935 & 0.939 & 1.00 & 0.943 & 0.943 & 1.00 \\
 & 500 & 0.949 & 0.949 & 1.00 & 0.944 & 0.944 & 1.00 & 0.939 & 0.941 & 1.00 \\
 & 1000 & 0.946 & 0.946 & 1.00 & 0.950 & 0.950 & 1.00 & 0.939 & 0.941 & 1.00 \\
\addlinespace
0.1 & 50 & 0.914 & 0.918 & 1.03 & 0.904 & 0.910 & 1.02 & 0.890 & 0.897 & 1.03 \\
 & 100 & 0.933 & 0.937 & 1.01 & 0.927 & 0.931 & 1.01 & 0.911 & 0.918 & 1.01 \\
 & 200 & 0.927 & 0.928 & 1.01 & 0.927 & 0.928 & 1.00 & 0.936 & 0.936 & 1.01 \\
 & 500 & 0.936 & 0.936 & 1.00 & 0.956 & 0.952 & 1.00 & 0.944 & 0.946 & 1.00 \\
 & 1000 & 0.951 & 0.951 & 1.00 & 0.938 & 0.938 & 1.00 & 0.950 & 0.951 & 1.00 \\
\addlinespace
0.25 & 50 & 0.924 & 0.928 & 1.03 & 0.921 & 0.929 & 1.02 & 0.910 & 0.915 & 1.03 \\
 & 100 & 0.932 & 0.937 & 1.02 & 0.917 & 0.922 & 1.01 & 0.923 & 0.930 & 1.01 \\
 & 200 & 0.941 & 0.940 & 1.01 & 0.928 & 0.929 & 1.01 & 0.943 & 0.946 & 1.01 \\
 & 500 & 0.941 & 0.940 & 1.00 & 0.948 & 0.949 & 1.00 & 0.961 & 0.957 & 1.00 \\
 & 1000 & 0.953 & 0.956 & 1.00 & 0.937 & 0.939 & 1.00 & 0.954 & 0.950 & 1.00 \\
\bottomrule
\end{tabular}
\begin{minipage}{0.92\linewidth}\footnotesize\smallskip
\textit{Notes:} Plug-in: unit-clustered variance estimator \eqref{eq:Vhat} with normal critical values. Perc.-$t$: symmetric wild bootstrap percentile-$t$ interval (Mammen multipliers, $B=999$). Length: average length of the percentile-$t$ interval relative to the plug-in interval. Nonlinear $g$, 1000 replications.
\end{minipage}
\end{table}

\clearpage
\section*{Appendix D: A weighted estimator}\label{app:weighted}
\addcontentsline{toc}{section}{Appendix D: A weighted estimator}
\renewcommand{\theequation}{D.\arabic{equation}}
\setcounter{equation}{0}

This appendix shows how the periods can be weighted without losing the simple structure of \eqref{eq:beta} or its invariance to additive unit effects. The composite error $\upsilon_{it}=\gamma_i^\top f_t+u_{it}$ is serially correlated within units whenever the unexplained loadings are nondegenerate. Write $\upsilon_i=(\upsilon_{i1},\ldots,\upsilon_{iT})^\top$, $u_i=(u_{i1},\ldots,u_{iT})^\top$, $\Sigma_\gamma=E(\gamma_i\gamma_i^\top)$ and $\Sigma_u=E(u_iu_i^\top)$. Since Assumption~\ref{a:exo} makes the cross products vanish,
\begin{equation}\label{eq:Sigmaups}
\Sigma_\upsilon=E(\upsilon_i\upsilon_i^\top)=F^\top\Sigma_\gamma F+\Sigma_u ,
\end{equation}
which is far from spherical when the unexplained loadings are large.

Let $\iota_T$ be the $T$-vector of ones, $M_\iota=I_T-T^{-1}\iota_T\iota_T^\top$, and let $\Psi$ be a $(T-1)\times T$ matrix with orthonormal rows that are orthogonal to $\iota_T$, so that $\Psi\Psi^\top=I_{T-1}$ and $\Psi^\top\Psi=M_\iota$. Let $\widehat\Xi_i$ be the $T\times Q$ matrix with rows $\widehat\xi_{it}^\top$, and let $\widehat y_i$ be the $T$-vector whose element $t$ is element $i$ of $M_\Phi y_t$. We consider weights of the form $\mathcal W=\Psi^\top\overline{\mathcal W}\Psi$, where $\overline{\mathcal W}$ is a symmetric positive definite $(T-1)\times(T-1)$ matrix. Equivalently, $\mathcal W$ is symmetric, has rank $T-1$ and satisfies $\mathcal W\iota_T=0$, so that it acts only on deviations from unit means. The weighted estimator is
\begin{equation}\label{eq:betaW}
\widehat\beta_{\mathcal W}=\Big(\sum_{i=1}^N\widehat\Xi_i^\top\mathcal W\,\widehat\Xi_i\Big)^{-1}\sum_{i=1}^N\widehat\Xi_i^\top\mathcal W\,\widehat y_i
=\Big(\sum_{i=1}^N\widehat Z_i^\top\overline{\mathcal W}\,\widehat Z_i\Big)^{-1}\sum_{i=1}^N\widehat Z_i^\top\overline{\mathcal W}\,\Psi\widehat y_i,
\end{equation}
with $\widehat Z_i=\Psi\widehat\Xi_i$. It is thus a generalised least squares regression of the projected data in orthogonal deviations, as in the fixed effects GLS estimator of \citet{kiefer1980}.

Three features of this construction matter. First, the projection step is the same for every weight. In the stacked regression of $y=(y_1^\top,\ldots,y_T^\top)^\top$ on the regressors and on the nuisance design $I_T\otimes\Phi(\overline X)$ with weight matrix $\mathcal W\otimes I_N$, the weighted projection onto the nuisance space is $I_T\otimes P_\Phi$, because $(I_T\otimes\Phi)^\top(\mathcal W\otimes I_N)(I_T\otimes\Phi)=\mathcal W\otimes\Phi^\top\Phi$. By the Frisch--Waugh--Lovell theorem, only the pooling of the period-wise residuals changes. Second, adding a time-invariant term $\alpha_i$ to every $y_{it}$ adds $(M_\Phi\alpha)_i\,\iota_T$ to $\widehat y_i$, which is annihilated by $\mathcal W$. The weighted estimator is therefore invariant to additive unit effects for any basis, without the condition on the basis required in Remark~\ref{rem:uses}. A weight $\mathcal W$ with $\mathcal W\iota_T\neq0$, such as the inverse of a full $T\times T$ covariance matrix, would not have this property. Third, when the basis spans the linear functions of the time averages, $\widehat\Xi_i^\top\iota_T=0$ by Remark~\ref{rem:uses}, and the choice $\overline{\mathcal W}=T^{-1}I_{T-1}$, that is $\mathcal W=T^{-1}M_\iota$, reproduces \eqref{eq:beta} exactly. The unweighted estimator is therefore a member of the class.

For the asymptotic theory, let $\widetilde\Xi_i$ be the $T\times Q$ matrix with rows $\widetilde\xi_{it}^\top$, and define
\[
A_{\mathcal W}=E\big(\widetilde\Xi_i^\top\mathcal W\,\widetilde\Xi_i\big),\qquad
\chi_i^{\mathcal W}=\widetilde\Xi_i^\top\mathcal W\,\upsilon_i,\qquad
\Omega_{\mathcal W}=E\big(\chi_i^{\mathcal W}\chi_i^{\mathcal W\top}\big).
\]
Since $\sum_{t=1}^T\widetilde\xi_{it}=T\overline x_i-E(T\overline x_i\mid\overline x_i)=0$, the columns of $\widetilde\Xi_i$ are orthogonal to $\iota_T$, so that $\widetilde\Xi_i^\top\mathcal W\widetilde\Xi_i\ge\lambda_{\min}(\overline{\mathcal W})\,\widetilde\Xi_i^\top M_\iota\widetilde\Xi_i=\lambda_{\min}(\overline{\mathcal W})\,\widetilde\Xi_i^\top\widetilde\Xi_i$. Hence $A_{\mathcal W}\ge\lambda_{\min}(\overline{\mathcal W})\,T\,V_{\widetilde\xi}$, which is positive definite by Assumption~\ref{a:id}. A natural feasible weight uses the residuals $\widehat\upsilon_i=(\widehat\upsilon_{i1},\ldots,\widehat\upsilon_{iT})^\top$ of \eqref{eq:beta},
\begin{equation}\label{eq:Sigmahat}
\widehat\Sigma_\upsilon=\frac1N\sum_{i=1}^N\widehat\upsilon_i\widehat\upsilon_i^\top,\qquad \widehat{\mathcal W}=\Psi^\top\big(\Psi\widehat\Sigma_\upsilon\Psi^\top\big)^{-1}\Psi .
\end{equation}
The weight $\widehat{\mathcal W}$ equals the Moore--Penrose inverse of $M_\iota\widehat\Sigma_\upsilon M_\iota$ and does not depend on the choice of $\Psi$. When the basis spans the linear functions of the time averages, \eqref{eq:beta} is itself invariant to additive unit effects by Remark~\ref{rem:uses}, so that such effects shift each $\widehat\upsilon_i$ by a multiple of $\iota_T$, which $\Psi$ annihilates. The feasible weight is then invariant as well. For inference, let $\widehat\upsilon_{it}^{\mathcal W}$ be element $i$ of $M_\Phi(y_t-X_t\widehat\beta_{\widehat{\mathcal W}})$, $\widehat\upsilon_i^{\mathcal W}=(\widehat\upsilon_{i1}^{\mathcal W},\ldots,\widehat\upsilon_{iT}^{\mathcal W})^\top$, and
\[
\widehat A_{\mathcal W}=\frac1N\sum_{i=1}^N\widehat\Xi_i^\top\widehat{\mathcal W}\,\widehat\Xi_i,\qquad
\widehat\chi_i^{\mathcal W}=\widehat\Xi_i^\top\widehat{\mathcal W}\,\widehat\upsilon_i^{\mathcal W},\qquad
\widehat V_{\mathcal W}=\widehat A_{\mathcal W}^{-1}\Big(\frac1N\sum_{i=1}^N\widehat\chi_i^{\mathcal W}\widehat\chi_i^{\mathcal W\top}\Big)\widehat A_{\mathcal W}^{-1}.
\]

\begin{proposition}\label{prop:w}
Let Assumptions~\ref{a:iid}--\ref{a:id} hold, and let $\widehat{\mathcal W}=\Psi^\top\widehat{\overline{\mathcal W}}\Psi$ with $\widehat{\overline{\mathcal W}}$ symmetric and $\widehat{\overline{\mathcal W}}\xrightarrow{p}\overline{\mathcal W}$, a positive definite matrix, and write $\mathcal W=\Psi^\top\overline{\mathcal W}\Psi$. Then:
\begin{itemize}
\item[(i)] If $\widehat{\overline{\mathcal W}}$ is unchanged when a time-invariant term $\alpha_i$ is added to every $y_{it}$, then so is $\widehat\beta_{\widehat{\mathcal W}}$, for any $\alpha\in\mathbb R^N$. This holds for a nonrandom weight with any basis, and for the weight in \eqref{eq:Sigmahat} when the basis spans the linear functions of the time averages.
\item[(ii)] $\sqrt N(\widehat\beta_{\widehat{\mathcal W}}-\beta)\xrightarrow{d}N\big(0,\;A_{\mathcal W}^{-1}\Omega_{\mathcal W}A_{\mathcal W}^{-1}\big)$.
\item[(iii)] If, in addition, $J^2/N\to0$, then $\widehat V_{\mathcal W}\xrightarrow{p}A_{\mathcal W}^{-1}\Omega_{\mathcal W}A_{\mathcal W}^{-1}$.
\item[(iv)] If $\Psi\Sigma_\upsilon\Psi^\top$ is positive definite, the weight in \eqref{eq:Sigmahat} satisfies $\widehat{\mathcal W}\xrightarrow{p}\mathcal W_*=\Psi^\top(\Psi\Sigma_\upsilon\Psi^\top)^{-1}\Psi$.
\item[(v)] If $E(\upsilon_i\upsilon_i^\top\mid x_{i1},\ldots,x_{iT},F)=\Sigma_\upsilon$ with $\Psi\Sigma_\upsilon\Psi^\top$ positive definite, then $\mathcal W_*$ minimises $A_{\mathcal W}^{-1}\Omega_{\mathcal W}A_{\mathcal W}^{-1}$ in the positive semidefinite order over the weights $\mathcal W=\Psi^\top\overline{\mathcal W}\Psi$, with minimum $[E(\widetilde\Xi_i^\top\mathcal W_*\widetilde\Xi_i)]^{-1}$.
\end{itemize}
\end{proposition}

Part (i) implies that, for the weights it covers, parts (ii)--(v) continue to hold when \eqref{eq:ife} contains an additive unit effect that is arbitrarily correlated with the regressors, provided the remaining assumptions hold for the other components. Parts (i)--(iv) do not require the conditional covariance in (v) to be constant, and only the efficiency ranking uses this condition. In the spherical case of Remark~\ref{rem:esf}, $\Psi\Sigma_\upsilon\Psi^\top=\sigma^2I_{T-1}$, so that $\mathcal W_*$ is proportional to $M_\iota$ and, for a basis that spans the linear functions of the time averages, \eqref{eq:beta} is the efficient member of the class. Otherwise, the gain from weighting increases with the serial correlation induced by $\Psi F^\top\Sigma_\gamma F\Psi^\top$. Since this matrix has rank at most $K$, the weighted estimator exploits the low-rank structure of the unexplained part of the common component through the within-unit covariance, again without requiring $K$ to be known, because $\widehat\Sigma_\upsilon$ is left unrestricted. If no additive unit effect beyond those covered by Assumption~\ref{a:mund} is present, the full inverse $\Sigma_\upsilon^{-1}$ is also a valid weight. Since it also uses the unit means of the composite error, it can be more efficient than $\mathcal W_*$, and the two coincide when $\iota_T$ is an eigenvector of $\Sigma_\upsilon$, because $\widetilde\Xi_i^\top\iota_T=0$. Restricting the weights to deviations from unit means trades this potential gain for robustness to additive unit effects that violate Assumption~\ref{a:mund}. A multiplier bootstrap for $\widehat\beta_{\widehat{\mathcal W}}$ replaces $\widehat V_{\widetilde\xi}$ and $\widehat\chi_i$ in \eqref{eq:boot} by $\widehat A_{\mathcal W}$ and $\widehat\chi_i^{\mathcal W}$. Its validity follows from the proof of Proposition~\ref{prop:boot}, using the mean-square bound for $\widehat\chi_i^{\mathcal W}$ established below.

\textbf{Proof of Proposition~\ref{prop:w}}: \emph{(i)} Adding $\alpha_i$ to every $y_{it}$ adds $M_\Phi\alpha$ to every $M_\Phi y_t$, and therefore $(M_\Phi\alpha)_i\,\iota_T$ to $\widehat y_i$, while $\widehat\Xi_i$ is unchanged. Since $\Psi\iota_T=0$, the numerator of \eqref{eq:betaW} is unchanged whenever the weight is. For the weight in \eqref{eq:Sigmahat}, when the basis spans the linear functions of the time averages, \eqref{eq:beta} is unchanged by Remark~\ref{rem:uses}, so the residuals $\widehat\upsilon_i$ change only by $(M_\Phi\alpha)_i\,\iota_T$. Hence $\Psi\widehat\Sigma_\upsilon\Psi^\top$, and therefore $\widehat{\mathcal W}$, is unchanged.

\emph{(ii)} For $t,s\le T$, write
\[
\widehat A_{ts}=\frac1NX_t^\top M_\Phi X_s,\qquad \widehat S_{ts}=\frac1NX_t^\top M_\Phi\big(G(\overline X)f_s+\upsilon_s\big).
\]
Since $M_\Phi$ is symmetric and idempotent, $\sum_{i=1}^N\widehat\Xi_i^\top\mathcal W\widehat\Xi_i=\sum_{t,s}\mathcal W_{ts}X_t^\top M_\Phi X_s$, and $M_\Phi y_s=M_\Phi X_s\beta+M_\Phi G(\overline X)f_s+M_\Phi\upsilon_s$. Hence
\begin{equation}\label{eq:A:betaW}
\widehat\beta_{\widehat{\mathcal W}}-\beta=\Big(\sum_{t,s}\widehat{\mathcal W}_{ts}\widehat A_{ts}\Big)^{-1}\sum_{t,s}\widehat{\mathcal W}_{ts}\widehat S_{ts}.
\end{equation}
First, $\widehat A_{ts}\xrightarrow{p}E(\widetilde\xi_{it}\widetilde\xi_{is}^\top)$ for every pair $(t,s)$. Substituting $X_t=m_t(\overline X)+\widetilde\xi_t$ gives the expansion in \eqref{eq:A:den} with $s$ in place of $t$ in the second factor. The term $N^{-1}\widetilde\xi_t^\top\widetilde\xi_s$ obeys the law of large numbers, and the remaining terms are $O_p(J/N)$ or $O(J^{-\kappa/2})$ by the Cauchy--Schwarz inequality and Lemma~\ref{lem:proj}(a)--(b). Since $T$ is fixed and $\widehat{\mathcal W}\xrightarrow{p}\mathcal W$, $\sum_{t,s}\widehat{\mathcal W}_{ts}\widehat A_{ts}\xrightarrow{p}A_{\mathcal W}$, which is positive definite.

Second, $\widehat S_{ts}=N^{-1}\sum_{i=1}^N\widetilde\xi_{it}\upsilon_{is}+o_p(N^{-1/2})$ for every pair $(t,s)$. With $c_s=M_\Phi G(\overline X)f_s$, the remainder part $N^{-1}X_t^\top c_s$ splits as in \eqref{eq:A:SR0}. The term $N^{-1}m_t(\overline X)^\top M_\Phi c_s$ is $O(J^{-\kappa})$ by the Cauchy--Schwarz inequality and \eqref{eq:la}. The term $N^{-1}\widetilde\xi_t^\top c_s$ has zero mean conditionally on $\overline X$ and conditional variance bounded by $CN^{-2}\|c_s\|^2=O(N^{-1}J^{-\kappa})$, so that it is $O_p(N^{-1/2}J^{-\kappa/2})$. Both are $o_p(N^{-1/2})$ by Assumption~\ref{a:sieve}(iii). The projection terms $N^{-1}\widetilde\xi_t^\top P_\Phi\upsilon_s$ and $N^{-1}m_t(\overline X)^\top M_\Phi\upsilon_s$ are bounded exactly as in Lemma~\ref{lem:proj}(d), because that argument uses only the conditional covariance of $\upsilon_s$ given $\mathcal X$, and they are $o_p(N^{-1/2})$. In particular, $\widehat S_{ts}=O_p(N^{-1/2})$.

Third, $\sum_{t,s}(\widehat{\mathcal W}_{ts}-\mathcal W_{ts})\widehat S_{ts}=o_p(1)\,O_p(N^{-1/2})=o_p(N^{-1/2})$, since the sum has $T^2$ terms. Combining the three steps with \eqref{eq:A:betaW},
\[
\sqrt N(\widehat\beta_{\widehat{\mathcal W}}-\beta)=A_{\mathcal W}^{-1}\frac1{\sqrt N}\sum_{i=1}^N\chi_i^{\mathcal W}+o_p(1).
\]
Conditionally on $F$, the $\chi_i^{\mathcal W}$ are i.i.d. They have mean zero, because $\widetilde\Xi_i$ is a function of $(x_{i1},\ldots,x_{iT})$ and $E(\upsilon_i\mid x_{i1},\ldots,x_{iT},F)=0$ by Assumptions~\ref{a:exo} and \ref{a:mund}(i). Their second moment is finite, because $E(\|\widetilde\xi_{it}\|^2\upsilon_{is}^2)=E[\|\widetilde\xi_{it}\|^2E(\upsilon_{is}^2\mid x_{i1},\ldots,x_{iT},F)]\le C\,E\|\widetilde\xi_{it}\|^2$ and the Cauchy--Schwarz inequality bounds the cross-period terms. The Lindeberg--L\'evy theorem and Slutsky's theorem give (ii).

\emph{(iii)} By the first and third steps of (ii), $\widehat A_{\mathcal W}\xrightarrow{p}A_{\mathcal W}$. By \eqref{eq:A:r} and \eqref{eq:A:a2}, with $\widehat\beta$ replaced by the $\sqrt N$-consistent $\widehat\beta_{\widehat{\mathcal W}}$,
\[
\widehat\xi_{it}\widehat\upsilon_{is}^{\mathcal W}-\widetilde\xi_{it}\upsilon_{is}=-\widehat\xi_{it}\widehat\xi_{is}^\top(\widehat\beta_{\widehat{\mathcal W}}-\beta)+\widetilde\xi_{it}a_{is}-r_{it}\upsilon_{is}-r_{it}a_{is}.
\]
The bounds \eqref{eq:A:four}--\eqref{eq:A:mid} apply to every pair $(t,s)$, since they rest on the Cauchy--Schwarz inequality applied to period-specific averages and on the conditional bound $E(\upsilon_{is}^2\mid\mathcal X)\le C$. Hence $N^{-1}\sum_{i=1}^N\|\widehat\xi_{it}\widehat\upsilon_{is}^{\mathcal W}-\widetilde\xi_{it}\upsilon_{is}\|^2=o_p(1)$ and $N^{-1}\sum_{i=1}^N\|\widehat\xi_{it}\widehat\upsilon_{is}^{\mathcal W}\|^2=O_p(1)$. Since $\widehat{\mathcal W}-\mathcal W=o_p(1)$ and $T$ is fixed, $N^{-1}\sum_{i=1}^N\|\widehat\chi_i^{\mathcal W}-\chi_i^{\mathcal W}\|^2=o_p(1)$. The argument in \eqref{eq:A:Omega} and the law of large numbers then give $N^{-1}\sum_{i=1}^N\widehat\chi_i^{\mathcal W}\widehat\chi_i^{\mathcal W\top}\xrightarrow{p}\Omega_{\mathcal W}$, and (iii) follows by the continuous mapping theorem.

\emph{(iv)} By \eqref{eq:A:a2}, $\widehat\upsilon_{it}-\upsilon_{it}=-\widehat\xi_{it}^\top(\widehat\beta-\beta)+a_{it}$. Hence
\[
\frac1N\sum_{i=1}^N(\widehat\upsilon_{it}-\upsilon_{it})^2\le2\|\widehat\beta-\beta\|^2\frac1N\sum_{i=1}^N\|\widehat\xi_{it}\|^2+\frac2N\sum_{i=1}^Na_{it}^2=O_p(N^{-1})+O_p(J/N+J^{-\kappa})=o_p(1).
\]
Since $N^{-1}\sum_{i=1}^N\upsilon_{it}^2=O_p(1)$, the Cauchy--Schwarz inequality gives $N^{-1}\sum_{i=1}^N\widehat\upsilon_{it}\widehat\upsilon_{is}-N^{-1}\sum_{i=1}^N\upsilon_{it}\upsilon_{is}=o_p(1)$, and the law of large numbers gives $\widehat\Sigma_\upsilon\xrightarrow{p}\Sigma_\upsilon$. Hence $\Psi\widehat\Sigma_\upsilon\Psi^\top\xrightarrow{p}\Psi\Sigma_\upsilon\Psi^\top$, and inversion is continuous at a positive definite matrix.

\emph{(v)} Let $Z_i=\Psi\widetilde\Xi_i$, $e_i=\Psi\upsilon_i$ and $S=\Psi\Sigma_\upsilon\Psi^\top$, so that $E(e_ie_i^\top\mid x_{i1},\ldots,x_{iT},F)=S$. For $\mathcal W=\Psi^\top\overline{\mathcal W}\Psi$, $\chi_i^{\mathcal W}=Z_i^\top\overline{\mathcal W}e_i$ and $A_{\mathcal W}=E(Z_i^\top\overline{\mathcal W}Z_i)$. Let $\chi_i^*=Z_i^\top S^{-1}e_i$ and $A_*=E(Z_i^\top S^{-1}Z_i)=E(\widetilde\Xi_i^\top\mathcal W_*\widetilde\Xi_i)$, which is positive definite by the argument above. Conditioning on the regressor history and $F$, $E(\chi_i^{\mathcal W}\chi_i^{*\top})=A_{\mathcal W}$ and $E(\chi_i^*\chi_i^{*\top})=A_*$. Therefore $\operatorname{Cov}(A_{\mathcal W}^{-1}\chi_i^{\mathcal W},A_*^{-1}\chi_i^*)=A_*^{-1}=\operatorname{Var}(A_*^{-1}\chi_i^*)$, and
\[
A_{\mathcal W}^{-1}\Omega_{\mathcal W}A_{\mathcal W}^{-1}-A_*^{-1}=\operatorname{Var}\big(A_{\mathcal W}^{-1}\chi_i^{\mathcal W}-A_*^{-1}\chi_i^*\big)\ge0 ,
\]
with equality at $\overline{\mathcal W}=S^{-1}$, that is, at $\mathcal W=\mathcal W_*$.\hfill\rule{1ex}{1ex}

\bibliographystyle{chicago}
\bibliography{KRSW_bib}

@article{ahn2001,
  author  = {Ahn, Seung Chan and Lee, Young Hoon and Schmidt, Peter},
  title   = {{GMM} estimation of linear panel data models with time-varying individual effects},
  journal = {Journal of Econometrics},
  year    = {2001},
  volume  = {101},
  number  = {2},
  pages   = {219--255}
}

@article{ahn2013,
  author  = {Ahn, Seung Chan and Lee, Young Hoon and Schmidt, Peter},
  title   = {Panel data models with multiple time-varying individual effects},
  journal = {Journal of Econometrics},
  year    = {2013},
  volume  = {174},
  number  = {1},
  pages   = {1--14}
}

@article{albrizio2017,
  author  = {Albrizio, Silvia and Kozluk, Tomasz and Zipperer, Vera},
  title   = {Environmental policies and productivity growth: Evidence across industries and firms},
  journal = {Journal of Environmental Economics and Management},
  year    = {2017},
  volume  = {81},
  pages   = {209--226}
}

@article{altonji2005,
  author  = {Altonji, Joseph G. and Matzkin, Rosa L.},
  title   = {Cross section and panel data estimators for nonseparable models with endogenous regressors},
  journal = {Econometrica},
  year    = {2005},
  volume  = {73},
  number  = {4},
  pages   = {1053--1102}
}

@article{ambec2013,
  author  = {Ambec, Stefan and Cohen, Mark A. and Elgie, Stewart and Lanoie, Paul},
  title   = {The {P}orter hypothesis at 20: Can environmental regulation enhance innovation and competitiveness?},
  journal = {Review of Environmental Economics and Policy},
  year    = {2013},
  volume  = {7},
  number  = {1},
  pages   = {2--22}
}

@article{bai2009,
  author  = {Bai, Jushan},
  title   = {Panel data models with interactive fixed effects},
  journal = {Econometrica},
  year    = {2009},
  volume  = {77},
  number  = {4},
  pages   = {1229--1279}
}

@article{bai2002,
  author  = {Bai, Jushan and Ng, Serena},
  title   = {Determining the number of factors in approximate factor models},
  journal = {Econometrica},
  year    = {2002},
  volume  = {70},
  number  = {1},
  pages   = {191--221}
}

@article{baiwang2016,
  author  = {Bai, Jushan and Wang, Peng},
  title   = {Econometric analysis of large factor models},
  journal = {Annual Review of Economics},
  year    = {2016},
  volume  = {8},
  pages   = {53--80}
}

@article{bester2009,
  author  = {Bester, C. Alan and Hansen, Christian},
  title   = {Identification of marginal effects in a nonparametric correlated random effects model},
  journal = {Journal of Business \& Economic Statistics},
  year    = {2009},
  volume  = {27},
  number  = {2},
  pages   = {235--250}
}

@misc{bontadini2023,
  author       = {Bontadini, Filippo and Corrado, Carol and Haskel, Jonathan and Iommi, Massimiliano and Jona-Lasinio, Cecilia},
  title        = {{EUKLEMS \& INTANProd}: Industry productivity accounts with intangibles},
  howpublished = {Luiss Lab of European Economics},
  year         = {2023},
  url          = {https://euklems-intanprod-llee.luiss.it/}
}

@article{carlino1998,
  author  = {Carlino, Gerald and DeFina, Robert},
  title   = {The differential regional effects of monetary policy},
  journal = {Review of Economics and Statistics},
  year    = {1998},
  volume  = {80},
  number  = {4},
  pages   = {572--587}
}

@incollection{chamberlain1984,
  author    = {Chamberlain, Gary},
  title     = {Panel data},
  booktitle = {Handbook of Econometrics},
  editor    = {Griliches, Zvi and Intriligator, Michael D.},
  volume    = {2},
  pages     = {1247--1318},
  publisher = {North-Holland},
  address   = {Amsterdam},
  year      = {1984}
}

@article{chamberlain1992,
  author  = {Chamberlain, Gary},
  title   = {Efficiency bounds for semiparametric regression},
  journal = {Econometrica},
  year    = {1992},
  volume  = {60},
  number  = {3},
  pages   = {567--596}
}

@incollection{chen2007,
  author    = {Chen, Xiaohong},
  title     = {Large sample sieve estimation of semi-nonparametric models},
  booktitle = {Handbook of Econometrics},
  editor    = {Heckman, James J. and Leamer, Edward E.},
  volume    = {6B},
  pages     = {5549--5632},
  publisher = {Elsevier},
  address   = {Amsterdam},
  year      = {2007}
}

@article{connor2007,
  author  = {Connor, Gregory and Linton, Oliver},
  title   = {Semiparametric estimation of a characteristic-based factor model of stock returns},
  journal = {Journal of Empirical Finance},
  year    = {2007},
  volume  = {14},
  number  = {5},
  pages   = {694--717}
}

@article{connor2012,
  author  = {Connor, Gregory and Hagmann, Matthias and Linton, Oliver},
  title   = {Efficient semiparametric estimation of the {F}ama--{F}rench model and extensions},
  journal = {Econometrica},
  year    = {2012},
  volume  = {80},
  number  = {2},
  pages   = {713--754}
}

@article{dechezlepretre2017,
  author  = {Dechezlepr{\^e}tre, Antoine and Sato, Misato},
  title   = {The impacts of environmental regulations on competitiveness},
  journal = {Review of Environmental Economics and Policy},
  year    = {2017},
  volume  = {11},
  number  = {2},
  pages   = {183--206}
}

@misc{David_Giacomuni_Jiao_Wang2026,
  author =       {David, J. and Giacomini, R. and Jiao, X. and Wang, W.},
  title =        {{DP}21934 Causal state-dependent local projections},
  eprint =         {CEPR Discussion Paper No. 21934. CEPR Press, Paris \& London},
  year =         {2026}
}

@misc{phillips2024,
      title={A Simple Interactive Fixed Effects Estimator for Short Panels}, 
      author={Robert F. Phillips and Benjamin D. Williams},
      year={2024},
      eprint={2410.12709},
      archivePrefix={arXiv},
      primaryClass={econ.EM},
      url={https://arxiv.org/abs/2410.12709}
}

@article{donald1994,
  author  = {Donald, Stephen G. and Newey, Whitney K.},
  title   = {Series Estimation of Semilinear Models},
  journal = {Journal of Multivariate Analysis},
  year    = {1994},
  volume  = {50},
  number  = {1},
  pages   = {30--40}
}

@article{fan2016,
  author  = {Fan, Jianqing and Liao, Yuan and Wang, Weichen},
  title   = {Projected principal component analysis in factor models},
  journal = {Annals of Statistics},
  year    = {2016},
  volume  = {44},
  number  = {1},
  pages   = {219--254}
}

@article{franco2017,
  author  = {Franco, Chiara and Marin, Giovanni},
  title   = {The effect of within-sector, upstream and downstream environmental taxes on innovation and productivity},
  journal = {Environmental and Resource Economics},
  year    = {2017},
  volume  = {66},
  number  = {2},
  pages   = {261--291}
}

@article{freyberger2018,
  author  = {Freyberger, Joachim},
  title   = {Non-parametric panel data models with interactive fixed effects},
  journal = {Review of Economic Studies},
  year    = {2018},
  volume  = {85},
  number  = {3},
  pages   = {1824--1851}
}

@article{hsiao2018,
  author  = {Hsiao, Cheng},
  title   = {Panel models with interactive effects},
  journal = {Journal of Econometrics},
  year    = {2018},
  volume  = {206},
  number  = {2},
  pages   = {645--673}
}

@article{jaffe1997,
  author  = {Jaffe, Adam B. and Palmer, Karen},
  title   = {Environmental regulation and innovation: A panel data study},
  journal = {Review of Economics and Statistics},
  year    = {1997},
  volume  = {79},
  number  = {4},
  pages   = {610--619}
}

@article{juodis2018,
  author  = {Juodis, Art{\=u}ras and Sarafidis, Vasilis},
  title   = {Fixed {$T$} dynamic panel data estimators with multifactor errors},
  journal = {Econometric Reviews},
  year    = {2018},
  volume  = {37},
  number  = {8},
  pages   = {893--929}
}

@article{juodis2022,
  author  = {Juodis, Art{\=u}ras and Sarafidis, Vasilis},
  title   = {A linear estimator for factor-augmented fixed-{$T$} panels with endogenous regressors},
  journal = {Journal of Business \& Economic Statistics},
  year    = {2022},
  volume  = {40},
  number  = {1},
  pages   = {1--15}
}

@article{kapetanios2008,
  author  = {Kapetanios, George},
  title   = {A bootstrap procedure for panel data sets with many cross-sectional units},
  journal = {Econometrics Journal},
  year    = {2008},
  volume  = {11},
  number  = {2},
  pages   = {377--395}
}

@article{keilbar2025,
  author  = {Keilbar, Georg and Rodr{\'i}guez-Poo, Juan M. and Soberon, Alexandra and Wang, Weining},
  title   = {A projection-based approach for interactive fixed effects panel data models},
  journal = {Econometric Reviews},
  volume = {45},
  issue = {1},
  pages = {93-110},
  year    = {2025}
}

@article{lanoie2008,
  author  = {Lanoie, Paul and Patry, Michel and Lajeunesse, Richard},
  title   = {Environmental regulation and productivity: Testing the {P}orter hypothesis},
  journal = {Journal of Productivity Analysis},
  year    = {2008},
  volume  = {30},
  number  = {2},
  pages   = {121--128}
}

@article{marin2021,
  author  = {Marin, Giovanni and Vona, Francesco},
  title   = {The impact of energy prices on socioeconomic and environmental performance: Evidence from {F}rench manufacturing establishments, 1997--2015},
  journal = {European Economic Review},
  year    = {2021},
  volume  = {135},
  pages   = {103739}
}

@article{moon2015,
  author  = {Moon, Hyungsik Roger and Weidner, Martin},
  title   = {Linear regression for panel with unknown number of factors as interactive fixed effects},
  journal = {Econometrica},
  year    = {2015},
  volume  = {83},
  number  = {4},
  pages   = {1543--1579}
}

@article{mundlak1978,
  author  = {Mundlak, Yair},
  title   = {On the pooling of time series and cross section data},
  journal = {Econometrica},
  year    = {1978},
  volume  = {46},
  number  = {1},
  pages   = {69--85}
}

@article{newey1997,
  author  = {Newey, Whitney K.},
  title   = {Convergence rates and asymptotic normality for series estimators},
  journal = {Journal of Econometrics},
  year    = {1997},
  volume  = {79},
  number  = {1},
  pages   = {147--168}
}

@article{ottonello2020,
  author  = {Ottonello, Pablo and Winberry, Thomas},
  title   = {Financial heterogeneity and the investment channel of monetary policy},
  journal = {Econometrica},
  year    = {2020},
  volume  = {88},
  number  = {6},
  pages   = {2473--2502}
}

@article{pesaran2006,
  author  = {Pesaran, M. Hashem},
  title   = {Estimation and inference in large heterogeneous panels with a multifactor error structure},
  journal = {Econometrica},
  year    = {2006},
  volume  = {74},
  number  = {4},
  pages   = {967--1012}
}

@article{porter1991,
  author  = {Porter, Michael E.},
  title   = {America's green strategy},
  journal = {Scientific American},
  year    = {1991},
  volume  = {264},
  number  = {4},
  pages   = {168}
}

@article{porter1995,
  author  = {Porter, Michael E. and van der Linde, Claas},
  title   = {Toward a new conception of the environment--competitiveness relationship},
  journal = {Journal of Economic Perspectives},
  year    = {1995},
  volume  = {9},
  number  = {4},
  pages   = {97--118}
}

@article{robertson2015,
  author  = {Robertson, Donald and Sarafidis, Vasilis},
  title   = {{IV} estimation of panels with factor residuals},
  journal = {Journal of Econometrics},
  year    = {2015},
  volume  = {185},
  number  = {2},
  pages   = {526--541}
}

@article{robinson1988,
  author  = {Robinson, Peter M.},
  title   = {Root-{N}-Consistent Semiparametric Regression},
  journal = {Econometrica},
  year    = {1988},
  volume  = {56},
  number  = {4},
  pages   = {931--954}
}

@article{rubashkina2015,
  author  = {Rubashkina, Yana and Galeotti, Marzio and Verdolini, Elena},
  title   = {Environmental regulation and competitiveness: Empirical evidence on the {P}orter hypothesis from {E}uropean manufacturing sectors},
  journal = {Energy Policy},
  year    = {2015},
  volume  = {83},
  pages   = {288--300}
}

@article{sarafidis2012,
  author  = {Sarafidis, Vasilis and Wansbeek, Tom},
  title   = {Cross-sectional dependence in panel data analysis},
  journal = {Econometric Reviews},
  year    = {2012},
  volume  = {31},
  number  = {5},
  pages   = {483--531}
}

@article{westerlund2013,
  author  = {Westerlund, Joakim and Urbain, Jean-Pierre},
  title   = {On the estimation and inference in factor-augmented panel regressions with correlated loadings},
  journal = {Economics Letters},
  year    = {2013},
  volume  = {119},
  number  = {3},
  pages   = {247--250}
}

@article{westerlund2015,
  author  = {Westerlund, Joakim and Urbain, Jean-Pierre},
  title   = {Cross-sectional averages versus principal components},
  journal = {Journal of Econometrics},
  year    = {2015},
  volume  = {185},
  number  = {2},
  pages   = {372--377}
}

@article{westerlund2019,
  author  = {Westerlund, Joakim and Petrova, Yana and Norkute, Milda},
  title   = {{CCE} in fixed-{$T$} panels},
  journal = {Journal of Applied Econometrics},
  year    = {2019},
  volume  = {34},
  number  = {5},
  pages   = {746--761}
}

@article{arkhangelsky2024,
  author  = {Arkhangelsky, Dmitry and Imbens, Guido W.},
  title   = {Fixed effects and the generalized {M}undlak estimator},
  journal = {Review of Economic Studies},
  year    = {2024},
  volume  = {91},
  number  = {5},
  pages   = {2545--2571}
}

@misc{brown2023,
  author        = {Brown, Nicholas and Butts, Kyle and Westerlund, Joakim},
  title         = {Simple difference-in-differences estimation in fixed-{$T$} panels},
  year          = {2023},
  eprint        = {2301.11358},
  archivePrefix = {arXiv},
  primaryClass  = {econ.EM}
}

@article{callaway2023,
  author  = {Callaway, Brantly and Karami, Sonia},
  title   = {Treatment effects in interactive fixed effects models with a small number of time periods},
  journal = {Journal of Econometrics},
  year    = {2023},
  volume  = {233},
  number  = {1},
  pages   = {184--208}
}

@article{wooldridge2025,
  author  = {Wooldridge, Jeffrey M.},
  title   = {Two-way fixed effects, the two-way {M}undlak regression, and difference-in-differences estimators},
  journal = {Empirical Economics},
  volume = {69},
  year    = {2025},
  pages   = {2545--2587},
  doi     = {10.1007/s00181-025-02807-z}
}

@article{kiefer1980,
  author  = {Kiefer, Nicholas M.},
  title   = {Estimation of fixed effect models for time series of cross-sections with arbitrary intertemporal covariance},
  journal = {Journal of Econometrics},
  year    = {1980},
  volume  = {14},
  number  = {2},
  pages   = {195--202}
}

\end{document}